\documentclass[12pt]{article}

\usepackage[utf8]{inputenc}
\usepackage[T1]{fontenc}
\usepackage[a4paper,margin=2.8cm]{geometry}
\usepackage{setspace}
\usepackage{amsmath,amssymb,amsthm}
\usepackage{bm}
\usepackage{graphicx}
\usepackage{booktabs}
\usepackage{xcolor}
\usepackage[round]{natbib}
\usepackage[hidelinks]{hyperref}
\usepackage[section]{placeins}
\usepackage[font=small]{caption}

\theoremstyle{plain}
\newtheorem{theorem}{Theorem}
\newtheorem{proposition}{Proposition}
\newtheorem{lemma}{Lemma}
\newtheorem{corollary}{Corollary}
\theoremstyle{remark}

\title{Should you switch? The spatial Monty Hall problem on a Markov random field}
\author{Yuri Calleo and Andrea Mazzitelli\\[4pt]
\small Universitas Mercatorum, Rome, Italy}
\date{}

\begin{document}

\maketitle
\thispagestyle{empty}

\noindent Running headline: The spatial Monty Hall problem

\begin{abstract}
\noindent Information about a spatial system is often disclosed by an informed party who chooses which empty regions to report, so that the choice is informative. We study this through a spatial Monty Hall problem: prizes follow an attractive autologistic Markov random field, and an informed host reveals empty regions under a protocol that may depend on distance. The posterior log-odds of a prize decompose exactly into a contagion term, which is all that conditioning on emptiness captures, and a selection term created by the host's choice. Under monotone protocols the two terms have opposite signs, and the protocol changes decisions only through the spatial variation of the selection term. Exact computation, simulations with disclosers of varying proximity and an application to gold deposits in Western Australia show that ignoring the protocol worsens calibration and can make search worse than random, and that the protocol can be learned from the disclosure.
\end{abstract}


\newpage

\section{Introduction}\label{sec:intro}

Information about a spatial system is often disclosed by someone who knows it better than the analyst. A local authority reports the parts of a search area already cleared, a mining company relinquishes the barren blocks of an exploration licence, a contractor lists the segments of a network found free of defects. Each report is negative information about the targets, and each is selected: the discloser knew where the targets were when deciding which empty regions to report. This paper asks how such selected negative information should be combined with a spatial model, and what is lost when the selection is ignored.

The simplest instance of the question is the Monty Hall problem \citep{Selvin1975, Gillman1992, Morgan1991, Rosenhouse2009}. A contestant chooses one of three doors; a host who knows where the single prize is hidden opens one of the remaining doors, always revealing a goat, and offers a switch. Switching wins with probability $2/3$. The lesson that has survived four decades of debate is not the number itself but the reason behind it. The host's choice of door is generated by an informed agent who follows a protocol, and it is the protocol, not merely the content of the opened door, that determines the correct posterior \citep{Gill2011, GrunwaldHalpern2003}. An ignorant host who happens to open an empty door leaves the remaining doors equiprobable; an informed host does not. In missing-data theory the corresponding condition is coarsening at random \citep{HeitjanRubin1991, Gill1997}; in geostatistics it is the problem of preferential sampling, where the locations at which a spatial process is observed depend on the process itself \citep{Diggle2010, Pati2011}; in economics it is the theory of strategic disclosure and Bayesian persuasion \citep{KamenicaGentzkow2011}. Yet the canonical problem has remained, almost without exception, aspatial. The doors are exchangeable labels, there is no notion of neighbourhood, and when there is more than one prize the prize locations are taken to be independent.

In the spatial disclosure problems above, the targets cluster in space and two forces act at once. Because targets cluster, learning that a sector is empty lowers the probability that its neighbours contain targets, which we call the contagion of emptiness. Because the discloser chose what to report knowing where the targets are, the report also carries the Monty Hall selection signal, which pushes probability towards the sectors that were not reported. Which of the two forces prevails, where, and by how much cannot be answered either by the classical puzzle, which ignores dependence, or by standard spatial updating, which ignores the protocol. The Monty Hall problem serves as the special case that fixes ideas and terminology; informative spatial disclosure is the object of study.

This paper introduces the spatial Monty Hall problem. The doors become the vertices of a graph, the prizes form a binary Markov random field \citep{Besag1974, KindermannSnell1980}, and the host reveals empty regions according to a protocol that may itself depend on geometry: the uniform informed host of the textbook, a one-parameter family of hosts that favour regions near to or far from the player, and the ignorant host. We show that the posterior log-odds that a vertex holds a prize split exactly into a contagion term, which is all that an analyst who treats the revelation as coarsened at random would compute, and a selection term, the spatial counterpart of the Monty Hall effect. Using the Fortuin--Kasteleyn--Ginibre (FKG) inequality \citep{FKG1971} we prove that, under an attractive field and any host whose behaviour is monotone in the prize configuration, the first term is never positive and the second never negative. This dominance concerns probabilities; decisions change only through the spatial variation of the selection term, and without monotonicity the sign of the selection term is not determined. With independent prizes the classical advantage of switching is recovered in closed form; under strong dependence it can reverse, and a host who reveals the nearest empty region leaks certainty about every region he skipped.

The numerical part has three components. On a $5\times5$ periodic lattice we compute every posterior exactly, over all $2^{25}$ configurations, which yields a phase diagram of where switching helps and where it hurts, the value of the disclosure and the cost of misjudging the protocol. On a $24\times24$ lattice divided into $64$ sectors, a Gibbs sampler whose invariant distribution is the exact posterior follows the consequences of disclosure for search, from a discloser who reports empty sectors at random to one who reports those nearest to the searcher. Accounting for the protocol improves calibration under every protocol, but it changes decisions substantially only when the protocol depends on geometry, and the gain grows steadily with the discloser's preference for proximity; that preference can itself be learned from the disclosure. Finally, we fit a covariate autologistic model to the gold deposits of the Murchison region of Western Australia and study disclosure scenarios on the observed field, complemented by out-of-sample checks on fields simulated from the fitted model and across the two halves of the region.

Section~\ref{sec:background} reviews related work, Section~\ref{sec:model} defines the game and Section~\ref{sec:theory} presents the theory, with proofs in Appendix~\ref{app:proofs}. Section~\ref{sec:computation} describes computation and estimation, Sections~\ref{sec:exact}--\ref{sec:application} report exact results, a simulation study and the application, and Section~\ref{sec:discussion} concludes.
\section{Background and related work}\label{sec:background}

The problem entered the statistical literature through a letter by \citet{Selvin1975}, and \citet{Rosenhouse2009} gives a book-length account of the literature that followed. \citet{Morgan1991} showed that the answer depends on how the host chooses between two empty doors when the contestant's first pick is correct, and \citet{Gill2011} argued that the problem is ``not a probability puzzle'' but an exercise in modelling, since different assumptions about the host lead to different answers. Behavioural studies document how persistently reasoners neglect the host's knowledge \citep{KraussWang2003}. To our knowledge, however, no existing formulation gives the doors a geometry, lets the prizes be spatially dependent or lets the host's protocol depend on distance.

The statistical core of the problem is the question of when it is legitimate to condition on what was observed and ignore how it came to be observed. \citet{GrunwaldHalpern2003} used the Monty Hall problem as their leading example. The answer is the coarsening-at-random (CAR) condition of \citet{HeitjanRubin1991}, itself a generalisation of the missing-at-random condition of \citet{Rubin1976}: the probability of observing a coarsened event must not depend on which element of that event is the truth \citep{Gill1997}. An informed host typically violates this condition, and that is why naive conditioning fails. In spatial statistics the same issue arises when sampling locations are chosen with knowledge of the field. \citet{Diggle2010} showed that ignoring such preferential sampling biases geostatistical inference, and \citet{Pati2011} developed Bayesian models with informative sampling locations. The informed host of this paper can be read as an extreme preferential sampler, who chooses where to observe precisely because he knows that the observation will be zero. Unlike the geostatistical setting, however, the analyst often knows, or can posit, the host's protocol exactly, so the selection mechanism can be written into the likelihood rather than estimated.

Search theory provides the applied context. Bayesian search theory \citep{Koopman1956, Stone1975} updates a prior over target locations after unsuccessful searches; its best-known recent application is the location of the wreckage of Air France flight 447 \citep{Stone2014}. There the negative information comes from the searcher's own effort, whose detection probability depends only on the cell searched, so the update satisfies CAR. Search games \citep{AlpernGal2003} model adversarial hiders on graphs but involve no third party who discloses empty regions, and in Bayesian persuasion \citep{KamenicaGentzkow2011} the sender is strategic, whereas our hosts follow fixed rules.

Finally, we model the prize field with the autologistic model of \citet{Besag1974}, a binary Markov random field equivalent to the Ising model with an external field \citep{KindermannSnell1980}; \citet{Hughes2011} review its statistical use on lattices. Two of its properties are central to what follows. With a non-negative interaction parameter the model is attractive and satisfies the FKG lattice condition \citep{FKG1971, Holley1974}, which yields correlation inequalities for monotone functions of the field. Its full conditional distributions are logistic, which keeps single-site Gibbs sampling \citep{GemanGeman1984} straightforward even after the host's selection mechanism has been folded into the target distribution.

\section{The spatial Monty Hall game}\label{sec:model}

We begin with the prize field. Let $G=(V,E)$ be a finite, simple, undirected graph with $n=|V|$ vertices and graph distance $d(\cdot,\cdot)$. Each vertex $v$ carries a binary variable $X_v\in\{0,1\}$, where $X_v=1$ means that a prize (a target, a deposit, a defect) is present at $v$. For a set $A\subseteq V$ we write $x_A=(x_v)_{v\in A}$, and $x_A=0$ denotes the event that $A$ contains no prize. Our prior for $X=(X_v)_{v\in V}$ is the autologistic model
\begin{equation}\label{eq:autologistic}
p_\theta(x)=\frac{1}{\mathcal{Z}(\theta)}\exp\Big\{\alpha\sum_{v\in V}x_v+\beta\sum_{\{u,v\}\in E}\mathbf{1}(x_u=x_v)\Big\},\qquad x\in\{0,1\}^V,
\end{equation}
with $\theta=(\alpha,\beta)$, $\alpha\in\mathbb{R}$ and $\beta\ge0$. The first term in the exponent governs how many prizes there are, larger values of $\alpha$ making occupied vertices more likely. The second term counts the edges whose two endpoints are in the same state, so that $\beta$ measures how strongly neighbouring vertices tend to agree, whether both are occupied or both are empty. Since $\mathbf{1}(x_u=x_v)=1-x_u-x_v+2x_ux_v$, model~\eqref{eq:autologistic} is the familiar autologistic model with vertex-specific main effects $\alpha-\beta\deg(v)$ and pairwise interaction $2\beta\ge0$, so that $\beta>0$ makes prizes cluster. On a regular graph, such as the periodic lattices of Sections~\ref{sec:exact} and~\ref{sec:case}, the agreement form and the standard form $\exp\{\sum_va_vx_v+\eta\sum_{\{u,v\}\in E}x_ux_v\}$ are the same model, with $\eta=2\beta$ and $a_v=\alpha-4\beta$; with boundaries they differ, because the agreement form gives a boundary vertex a larger main effect, by $\beta$ per missing neighbour. We use the agreement form because it treats occupied and empty neighbours symmetrically. The theory of Section~\ref{sec:theory} holds for any attractive pairwise field, and for the free-boundary application we also fitted the standard form (Section~\ref{sec:application}).

On a vertex-transitive graph, such as a periodic lattice, all marginal probabilities $\rho=P_\theta(X_v=1)$ coincide. For each $\beta$ there is then a unique value $\alpha(\beta;\rho)$ that delivers a given prevalence $\rho$, and we use this calibration throughout the numerical work, so that the effect of dependence can be separated from that of prevalence; $\beta=0$ gives independent Bernoulli$(\rho)$ variables. In applications the main effect may vary with observed covariates, $\alpha_v=\bm{z}_v^{\top}\bm{\gamma}$, in which case $\alpha\sum_vx_v$ is replaced by $\sum_v\alpha_vx_v$; unless stated otherwise, all results below hold in this generality. The classical problem is the special case of the complete graph on three vertices with exactly one prize (Proposition~\ref{prop:classical}); our interest is in the multi-prize field, in which the number of prizes is random and their locations are positively associated.

The game has three steps. The player first commits to a vertex $c\in V$ without knowing $X$. A host who observes $X$ then opens a region $R$, chosen from a family $\mathcal{R}_c$ of admissible regions, each a non-empty subset of $V\setminus\{c\}$, and shows that it contains no prize. The region is selected according to a protocol $q(R\mid x,c)$, a probability distribution over $\mathcal{R}_c$ defined for every $c$ and every configuration $x$ in which at least one admissible region is empty. Finally, the player observes $\mathcal{D}=(c,R)$ and chooses a vertex $s\in V\setminus R$, staying if $s=c$ and switching otherwise; she wins if $X_s=1$. The admissible regions may be single vertices, as in the classical game, or larger sets such as graph balls or the blocks of a partition, which we call sectors. With sectors, the natural decision is a sector and the player wins if it contains at least one prize. In the applications of Sections~\ref{sec:case} and~\ref{sec:application} we call the host the discloser and the player the searcher; an analyst is a rule for computing the posterior on which the searcher acts, and analysts differ only in the prior and the protocol that they assume.

We call a protocol truthful if $q(R\mid x,c)=0$ whenever $x_R\neq0$, that is, if the host never opens a region that contains a prize. For a truthful protocol the only part of $q$ that matters for inference is its value on the configurations in which $R$ is empty, and we call it the selection weight,
\begin{equation}\label{eq:weight}
W_R(x)=q(R\mid x,c),\qquad x\in\{0,1\}^V,\ x_R=0,
\end{equation}
suppressing the dependence on $c$. The selection weight answers the question that the classical puzzle teaches us to ask: given the whole configuration $x$, how likely was the host to open precisely the region that he opened?

We consider four kinds of host, summarised in Table~\ref{tab:protocols}. The uniform informed host, denoted U, opens one of the empty admissible regions at random, each with the same probability,
\begin{equation}\label{eq:uniform}
q_{\mathrm U}(R\mid x,c)=\frac{\mathbf{1}(x_R=0)}{N_c(x)},\qquad N_c(x)=\sum_{R'\in\mathcal{R}_c}\mathbf{1}(x_{R'}=0).
\end{equation}
Here $N_c(x)$ is the number of admissible regions that are empty under $x$, so that the host's choice is the more informative the fewer empty regions he had to choose from. With $G=K_3$, one prize and $\mathcal{R}_c$ the two other doors, this is the textbook host. Geometry enters through a family of kernel hosts, denoted K$_\lambda$, who weight the empty regions according to their distance from the player's choice,
\begin{equation}\label{eq:kernel}
q_\lambda(R\mid x,c)=\frac{\mathbf{1}(x_R=0)\,\kappa_\lambda(R,c)}{Z_\lambda(x,c)},\qquad \kappa_\lambda(R,c)=e^{-\lambda d(c,R)},
\end{equation}
where $d(c,R)=\min_{v\in R}d(c,v)$ and the normalising sum
\[
Z_\lambda(x,c)=\sum_{R'\in\mathcal{R}_c}\kappa_\lambda(R',c)\,\mathbf{1}(x_{R'}=0)
\]
runs over the empty admissible regions only. The proximity parameter $\lambda\in\mathbb{R}$ describes the host's preference. With $\lambda=0$ we recover the uniform host; $\lambda>0$ describes a host who tends to open regions near the player, as a coordinator who wishes to spare the searcher a journey would, and $\lambda<0$ a host who opens distant regions first.

In the limits $\lambda\to+\infty$ and $\lambda\to-\infty$ we obtain the proximal and distal hosts, denoted P and D, who always open an empty region at minimal or maximal distance from $c$, breaking ties at random. Writing $\delta(x)=\min\{d(c,R'):R'\in\mathcal{R}_c,\,x_{R'}=0\}$ for the distance of the nearest empty region and $E_\delta(x)$ for the number of empty admissible regions at that distance, the proximal host has
\begin{equation}\label{eq:proximal}
q_{\mathrm P}(R\mid x,c)=\frac{\mathbf{1}(x_R=0)\,\mathbf{1}\{d(c,R)=\delta(x)\}}{E_{\delta(x)}(x)},
\end{equation}
and the distal host is defined in the same way with the maximum in place of the minimum. The second indicator in~\eqref{eq:proximal} is what makes these hosts so informative: the proximal host can open $R$ only if every region closer to $c$ is occupied. Finally, the ignorant host, denoted I, draws a region $R\sim g(\cdot\mid c)$ independently of $x$ and shows its content, which may be a prize. If the region turns out to be empty, the player learns the event $\{X_R=0\}$ and nothing more.

\begin{table}[t]
\centering
\caption{Host protocols. All informed hosts are truthful; the naive analyst treats $W_R$ as constant.}\label{tab:protocols}
\small
\begin{tabular}{@{}llll@{}}
\toprule
Protocol & Knows $x$? & Selection weight $W_R(x)$ on $\{x_R=0\}$ & Satisfies CAR?\\
\midrule
Ignorant (I) & no & $g(R\mid c)$ & yes\\
Uniform (U) & yes & $1/N_c(x)$ & no\\
Kernel (K$_\lambda$) & yes & $\kappa_\lambda(R,c)/Z_\lambda(x,c)$ & no\\
Proximal (P) & yes & $\mathbf{1}\{d(c,R)=\delta(x)\}/E_{\delta(x)}(x)$ & no\\
Distal (D) & yes & as P, with the maximal distance & no\\
\bottomrule
\end{tabular}
\end{table}

Once the revelation has been observed, Bayes' theorem combines the prior with the probability that the host would have acted as he did,
\begin{equation}\label{eq:posterior}
\pi(x\mid\mathcal{D})=\frac{p_\theta(x)\,q(R\mid x,c)}{\sum_{y}p_\theta(y)\,q(R\mid y,c)}\;\propto\;p_\theta(x)\,\mathbf{1}(x_R=0)\,W_R(x).
\end{equation}
The right-hand side shows how the update works. Configurations in which $R$ contains a prize are ruled out, and the surviving configurations are reweighted by the selection weight, so that those in which the host was more likely to open $R$ gain posterior mass. The quantity that drives the decision is the posterior prize probability $\pi_s=P(X_s=1\mid\mathcal{D})$ of each candidate vertex. The Bayes decision is $s^\star=\arg\max_{s\in V\setminus R}\pi_s$. We distinguish three quantities, all conditional on the host revealing an empty region: the value of the protocol, $\mathcal{V}(q)=\mathbb{E}_q\{\max_{s\notin R}\pi_s\}$, which is the win probability of optimal play, the expectation being over $X\sim p_\theta$ and $R\sim q(\cdot\mid X,c)$; the value of the disclosure, $\mathcal{V}(q)-\mathcal{V}_0$, where $\mathcal{V}_0=\max_sP_\theta(X_s=1)$ is the value of a decision taken without it; and, when decisions are computed under an assumed protocol $\tilde q$ while the true one is $q$, the win probability $\mathcal{W}(q,\tilde q)=\mathbb{E}_q\{\pi_{\tilde s}\}$, with $\tilde s$ the maximiser of the posterior under $\tilde q$, and the regret $\mathcal{V}(q)-\mathcal{W}(q,\tilde q)\ge0$.

\begin{figure}[t]
\centering
\includegraphics[width=\textwidth]{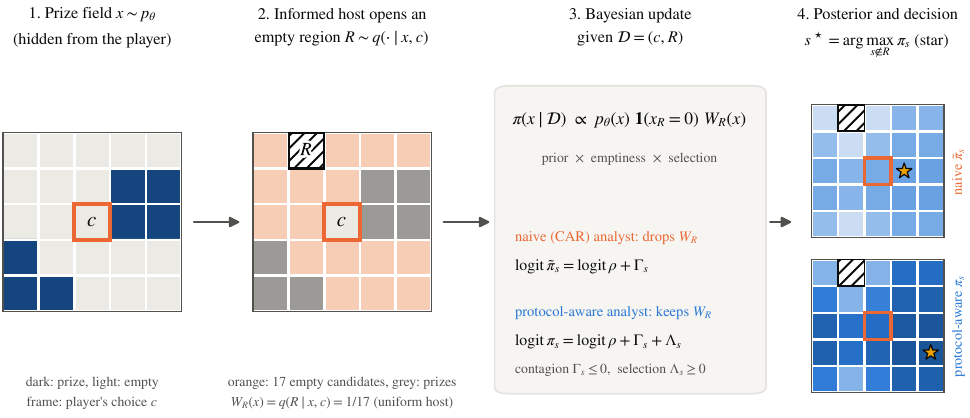}
\caption{Schematic of the game and its analysis. (1) A prize configuration is drawn from $p_\theta$ and hidden from the player, who holds $c$. (2) The host opens an empty region $R$; under the uniform host the selection weight is the reciprocal of the number of empty candidates. (3) The naive analyst drops $W_R$ and keeps only the contagion term; the protocol-aware analyst keeps both terms. (4) Exact posteriors of the two analysts ($5\times5$ torus, $\rho=0.3$, $\beta=0.6$); stars mark each analyst's best switch. The lattice is periodic: cells on opposite edges of each map are neighbours.}\label{fig:method}
\end{figure}

Figure~\ref{fig:method} summarises the procedure. Only the host observes the configuration drawn from $p_\theta$. The player sees $\mathcal{D}=(c,R)$ and combines three ingredients, the prior, the emptiness of $R$ and the selection weight $W_R$, before comparing the posterior prize probabilities of the remaining vertices. The distinction between an analyst who uses only the first two ingredients and one who uses all three is made precise by Theorem~\ref{thm:decomp} below.

An analyst who ignores the protocol conditions on the event $\{X_R=0\}$ alone and obtains $\tilde\pi_s=P_\theta(X_s=1\mid X_R=0)$. We call this analyst naive, since she implicitly assumes that the revelation was coarsened at random. The following result, proved in Appendix~\ref{app:proofs}, separates what she gets right from what she misses.

\begin{theorem}[Contagion--selection decomposition]\label{thm:decomp}
For any prior $p_\theta$ (not necessarily of the form~\eqref{eq:autologistic}), any truthful protocol and any $s\notin R$ with $0<\pi_s<1$,
\begin{equation}\label{eq:decomp}
\operatorname{logit}\pi_s=\operatorname{logit}P_\theta(X_s=1)+\underbrace{\Gamma_s(R)}_{\text{contagion}}+\underbrace{\Lambda_s(R)}_{\text{selection}},
\end{equation}
where
\begin{align}
\Gamma_s(R)&=\operatorname{logit}P_\theta(X_s=1\mid X_R=0)-\operatorname{logit}P_\theta(X_s=1),\label{eq:gamma}\\
\Lambda_s(R)&=\log\mathbb{E}_\theta\{W_R(X)\mid X_s=1,X_R=0\}-\log\mathbb{E}_\theta\{W_R(X)\mid X_s=0,X_R=0\}.\label{eq:lambda}
\end{align}
\end{theorem}

The two terms have a simple reading. The contagion term $\Gamma_s$ depends only on the prior and on the revealed region: it is the change in the log-odds of a prize at $s$ produced by learning that $R$ is empty, and it is the whole of the naive analyst's update. The selection term $\Lambda_s$ is the spatial Monty Hall effect. It compares the average probability that the host would have opened $R$ in the worlds where $s$ holds a prize with the same average in the worlds where $s$ is empty; if the host was more likely to open $R$ when $s$ is occupied, the revelation is evidence for a prize at $s$. In the classical game, with one prize on $K_3$ and $s$ the unopened door, $\Gamma_s=\log2$ because the prize must then be at $c$ or at $s$, and $\Lambda_s=\log2$ because the host is forced to open $R$ when the prize is at $s$ but chooses it only half of the time when the prize is at $c$; hence $\operatorname{logit}\pi_s=\log(1/2)+\log2+\log2=\log2$ and $\pi_s=2/3$. The naive analysis is therefore correct precisely when the selection term vanishes identically, which is the coarsening-at-random condition.

\begin{proposition}[When naive conditioning is correct]\label{prop:car}
The naive posterior $p_\theta(x\mid x_R=0)$ coincides with~\eqref{eq:posterior} for every prior $p_\theta$ with full support on $\{x_R=0\}$ if and only if $W_R(x)$ is constant on $\{x:x_R=0\}$. This holds for the ignorant host. For a kernel host with full-support prior it fails as soon as some admissible region $R'$ satisfies $R'\not\subseteq R$, in which case the two posteriors differ.
\end{proposition}

Proposition~\ref{prop:car} restates, in the present setting, the characterisation of CAR by \citet{HeitjanRubin1991} and \citet{GrunwaldHalpern2003}, and makes precise the sense in which the spatial Monty Hall problem is a problem of non-ignorable revelation.

\section{Theory}\label{sec:theory}

This section shows that the spatial game contains the classical problem, reproduces the advantage of switching under independence, gives the two terms of Theorem~\ref{thm:decomp} opposite signs under attractive dependence and monotone protocols, and can either reverse the classical prescription or leak certainty. Proofs are in Appendix~\ref{app:proofs}.

\begin{proposition}[Classical game]\label{prop:classical}
Let the prior be uniform over the $n$ configurations with exactly one prize, let $\mathcal{R}_c$ be the family of $m$-subsets of $V\setminus\{c\}$ with $1\le m\le n-2$, and let the host be uniform. Then, irrespective of the graph,
\begin{equation}\label{eq:classical}
\pi_c=\frac1n,\qquad \pi_s=\frac{n-1}{n\,(n-1-m)}\quad\text{for every }s\notin R\cup\{c\}.
\end{equation}
\end{proposition}

With $n=3$ and $m=1$ this gives the familiar $1/3$ and $2/3$, and with $m=n-2$ it gives $1/n$ and $(n-1)/n$, the ``million doors'' version of the puzzle. The proposition shows that the selection weight is all that is needed: under the uniform host it equals $1/\binom{n-1}{m}$ when the prize is at $c$, because the host can then open any $m$ of the other doors, and $1/\binom{n-2}{m}$ when the prize is elsewhere, because one door is then off limits.

With several independent prizes the posterior has a closed form that, to our knowledge, has not appeared before.

\begin{theorem}[Independent field]\label{thm:indep}
Let $\beta=0$, so that the variables $X_v$ are independent Bernoulli$(\rho)$ with $0<\rho<1$, let $\mathcal{R}_c=\{\{v\}:v\neq c\}$, and let the host be uniform. Then $\pi_c=\rho$ and, for every $s\notin\{c\}\cup R$,
\begin{equation}\label{eq:indep}
\pi_s=\frac{(n-1)\,\rho\,(1-\rho^{\,n-2})}{(n-2)\,(1-\rho^{\,n-1})}.
\end{equation}
Consequently:
\begin{enumerate}
\item[(a)] $\pi_s>\pi_c$ for every $n\ge3$ and $\rho\in(0,1)$, so switching to any unopened vertex strictly dominates staying;
\item[(b)] the relative advantage $\pi_s/\pi_c$ decreases from $(n-1)/(n-2)$ as $\rho\to0$ to $1$ as $\rho\to1$;
\item[(c)] for $n=3$, $\pi_s=2\rho/(1+\rho)$, which coincides with the classical value $2/3$ exactly when $\rho=1/2$.
\end{enumerate}
\end{theorem}

The mechanism is that of the classical game: the host chooses among the empty vertices, and there is one more of them when $s$ is empty than when it is occupied, so observing that he opened $R$ is slightly more likely when $s$ holds a prize. The limiting ratio in part~(b) is exactly $\pi_s/\pi_c$ in~\eqref{eq:classical} with $m=1$: when prizes are rare the independent game behaves like the single-prize game, and as they become common the host is less constrained and his choice carries less information. By part~(b) the absolute gain from switching is at most $\rho/(n-2)$, so on large graphs a single revelation dilutes the Monty Hall effect, which is why the simulation study of Section~\ref{sec:case} lets the host reveal several regions.

We now allow $\beta>0$. To obtain sign results we need a mild condition on the host. We call a truthful protocol monotone if its selection weight $W_R(x)$ is non-decreasing in $x$, coordinatewise, on $\{x:x_R=0\}$; in words, adding prizes elsewhere never makes the host less likely to have opened $R$. All the informed hosts of Section~\ref{sec:model} have this property, because adding a prize can only remove alternatives that the host might otherwise have chosen.

\begin{lemma}\label{lem:monotone}
The uniform, kernel ($\lambda\in\mathbb{R}$), proximal and distal hosts are monotone, and so are their versions that reveal several regions at once (Section~\ref{sec:gibbs}). The ignorant host has constant weight.
\end{lemma}

\begin{theorem}[Opposite signs]\label{thm:fkg}
Let $p$ be any attractive pairwise binary Markov random field on $G$, in particular~\eqref{eq:autologistic} with $\beta\ge0$ and possibly vertex-specific main effects, and let the protocol be monotone. Then for every revealed region $R$ and every $s\notin R$:
\begin{enumerate}
\item[(i)] $\Gamma_s(R)\le0$: revealing emptiness never raises the naive probability of a prize anywhere;
\item[(ii)] $\Lambda_s(R)\ge0$, including at the player's own vertex $s=c$: accounting for the host's knowledge never lowers it;
\item[(iii)] hence $P(X_s=1\mid X_R=0)\le\pi_s$, that is, the protocol-aware posterior dominates the naive posterior vertex by vertex.
\end{enumerate}
\end{theorem}

\begin{figure}[t]
\centering
\includegraphics[width=\textwidth]{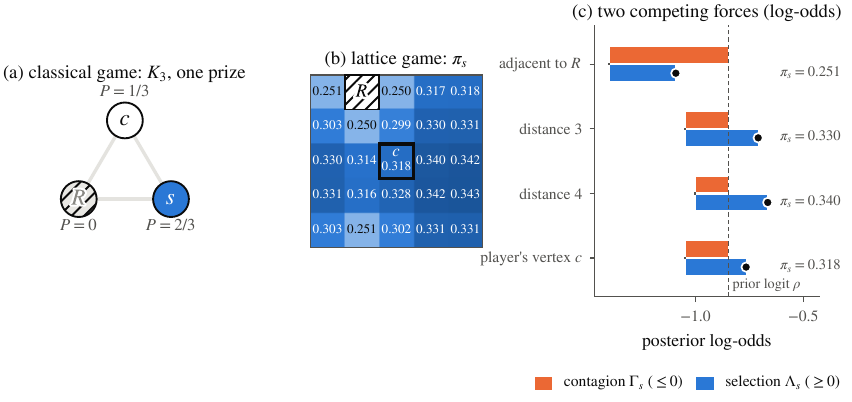}
\caption{From the classical to the spatial Monty Hall problem. (a) The textbook game. (b) The spatial game on a $5\times5$ torus ($\rho=0.3$, $\beta=0.6$): the player holds the framed vertex $c$, the host opens the hatched vertex $R$, and cells show exact posteriors $\pi_s$. (c) Decomposition~\eqref{eq:decomp} for four vertices into contagion (orange) and selection (blue); dots mark the posterior log-odds and the dashed line the prior. The lattice is periodic: cells on opposite edges of each map are neighbours.}\label{fig:concept}
\end{figure}

Theorem~\ref{thm:fkg} formalises the picture of Figure~\ref{fig:concept}(c): with spatial dependence the revelation becomes a two-sided signal. Emptiness is a decreasing event and occupation of $s$ an increasing one, so in an attractive field they are negatively correlated, which gives the sign of the contagion term; the selection weight and occupation of $s$ are both increasing, which gives the sign of the selection term. By part~(iii), an analyst who sees only the contagion term systematically underestimates prize probabilities after an informed revelation, whatever the geometry of the graph. With independent prizes the contagion term vanishes, and the classical prescription extends to every monotone host.

\begin{corollary}[Switching never hurts under independence]\label{cor:indep}
If $\beta=0$ and all marginals equal $\rho$, then for every monotone protocol whose selection weight does not depend on $x_c$, in particular the uniform, kernel, proximal and distal hosts, $\pi_c=\rho\le\pi_s$ for all $s\notin R$.
\end{corollary}

Part~(iii) of Theorem~\ref{thm:fkg} concerns probabilities, not decisions, which depend only on how the candidates are ranked.

\begin{corollary}[Rankings]\label{cor:ranking}
For any truthful protocol and candidate vertices $s_1,s_2\notin R$, the protocol-aware analyst ranks $s_1$ above $s_2$ if and only if $\operatorname{logit}\tilde\pi_{s_1}-\operatorname{logit}\tilde\pi_{s_2}>\Lambda_{s_2}(R)-\Lambda_{s_1}(R)$, where $\tilde\pi_s=P_\theta(X_s=1\mid X_R=0)$. In particular, if $\Lambda_s(R)$ does not depend on $s\notin R$, the naive and protocol-aware analysts rank the candidates identically and take the same decision, although their probabilities differ.
\end{corollary}

Under the uniform host the selection weight depends on the configuration only through the number of empty regions, so the selection term varies little across vertices (Figure~\ref{fig:anatomy}b) and the protocol matters mainly for calibration; under distance-dependent hosts it varies strongly with position and the ranking changes.

Monotonicity is a substantive condition: a discloser whose choice depends on costs or incentives that involve the prize configuration need not satisfy it.

\begin{proposition}[Decreasing and non-monotone protocols]\label{prop:nonmono}
Let $p$ be as in Theorem~\ref{thm:fkg}. If $W_R(x)$ is non-increasing in $x$ on $\{x:x_R=0\}$, then $\Lambda_s(R)\le0$ and $\pi_s\le P(X_s=1\mid X_R=0)$ for every $s\notin R$, so that contagion and selection act in the same direction.
\end{proposition}

Without monotonicity in either direction no sign can be guaranteed. A discreet host who opens an empty vertex $R$ with probability proportional to $e^{-\eta o_R(x)}$, where $o_R(x)$ is the number of occupied neighbours of $R$, avoids revealing vertices that border prizes; on the $5\times5$ torus of Section~\ref{sec:exact} ($\rho=0.3$, $\beta=0.6$, $\eta=1$) his selection term is $-0.35$ next to $R$ and up to $0.53$ far from it, so the naive posterior is too high next to $R$ and too low elsewhere (Figure~S3 of the Supporting Information). For a discloser of unknown motivation the direction of the naive bias is therefore itself unknown.

Dependence is precisely what can break the classical prescription. Part~(a) of the next result is an existence result, built on a graph on which contagion cannot reach the player's vertex; part~(b) shows why the same limit cannot produce a reversal on a connected graph.

\begin{theorem}[Reversal under strong dependence]\label{thm:reversal}
Let $\alpha_v\equiv\alpha$ be fixed and let the host be a kernel host with fixed $\lambda$. (a) Let $G$ have a connected component $K$ containing $R$ and $s$, and let $c$ lie in a different component $K'$. Then, as $\beta\to\infty$,
\begin{equation}\label{eq:reversal}
\pi_s\le B_\lambda\,2^{|K|}e^{|\alpha||K|}\,e^{-\beta}\;\longrightarrow\;0,\qquad
\liminf_{\beta\to\infty}\pi_c\;\ge\;\frac{e^{\alpha|K'|}}{1+e^{\alpha|K'|}}>0,
\end{equation}
where $B_\lambda=\sum_{R'\in\mathcal{R}_c}\kappa_\lambda(R',c)/\kappa_\lambda(R,c)$. In particular there is $\beta_0<\infty$ such that staying is strictly better than switching to $s$ for all $\beta>\beta_0$. (b) If $G$ is connected, then $\pi_v\le B_\lambda\,2^{n}e^{|\alpha|n}e^{-\beta}\to0$ for every $v\notin R$, including $v=c$.
\end{theorem}

The mechanism is transparent. In a strongly coupled component a single empty region makes the whole component almost surely empty, so contagion overwhelms selection, while the player's vertex, lying in a different component, still benefits from selection. On a connected graph both $\pi_c$ and $\pi_s$ vanish in the limit, so the comparison is decided at finite dependence, and Section~\ref{sec:exact} shows that on the torus the reversal is indeed strongest at intermediate $\beta$.

Distance-dependent protocols open a further channel of information that has no counterpart in the classical problem: what the host did not open. A proximal host who opens a region at distance three from the player implicitly declares that no closer region was empty.

\begin{theorem}[Revelation by omission]\label{thm:omission}
Let the host be proximal, let the prior be arbitrary, and suppose that the observed revelation $\mathcal{D}=(c,R)$ has positive probability. Then every admissible region strictly closer to $c$ than $R$ contains at least one prize with posterior probability one:
\begin{equation}\label{eq:omission}
P\big(X_{R'}\neq0\mid\mathcal{D}\big)=1\qquad\text{for all }R'\in\mathcal{R}_c\text{ with }d(c,R')<d(c,R).
\end{equation}
In particular, with single-vertex regions, $\pi_v=1$ for every $v$ with $1\le d(c,v)<d(c,R)$. The analogous statement holds for the distal host with ``strictly farther'' in place of ``strictly closer''. Moreover, for every $x$, $\pi^{(\lambda)}(x\mid\mathcal{D})\to\pi^{\mathrm P}(x\mid\mathcal{D})$ as $\lambda\to+\infty$, where $\pi^{(\lambda)}$ and $\pi^{\mathrm P}$ denote the posteriors under the kernel and proximal hosts.
\end{theorem}

The certainty is created by the protocol alone, whatever the prior: it follows from the support of a deterministic rule, not from the spatial model or the data, and it disappears for every finite $\lambda$. We therefore treat the proximal host as a limiting benchmark and study finite $\lambda$ in Sections~\ref{sec:case} and~\ref{sec:application}. Spatial dependence then propagates it, because vertices adjacent to the regions that must be occupied, including the player's own vertex, inherit a high posterior probability. An analyst who ignores the protocol sees instead a ring of empty regions around $c$ and concludes, through the contagion term, that the neighbourhood of $c$ is barren: the naive analysis gets the direction of the update wrong exactly where it matters most.
\section{Computation and inference}\label{sec:computation}

Every quantity of interest in Section~\ref{sec:model} is a ratio of sums over configurations of the field. We use three computational tools: exact enumeration on a small lattice, a Gibbs sampler whose invariant distribution is the exact posterior on larger domains, and Monte Carlo maximum likelihood for the field parameters.

\label{sec:enum}For the exact study we take the $5\times5$ periodic lattice (torus) with nearest-neighbour edges, so that $n=25$, $|E|=50$ and every vertex has degree four. Periodicity removes boundary effects: all marginals equal $\rho$, and every difference between vertices can be attributed to the revelation. The player's vertex $c$ is the centre, the admissible regions are the $24$ other vertices, and their distances from $c$ are $1,2,3$ and $4$ with multiplicities $4,8,8$ and $4$. A brute-force evaluation would visit all $2^{25}\approx3.4\times10^7$ configurations for each parameter value, but two observations make this unnecessary. First, the prior weight in~\eqref{eq:autologistic} depends on $x$ only through the number of prizes, $S_1(x)=\sum_vx_v$, and the number of agreeing edges, $S_2(x)=\sum_{\{u,v\}\in E}\mathbf{1}(x_u=x_v)$. Second, the selection weight of the uniform host depends on $x$ only through the number of empty admissible vertices, $N_c(x)=(n-1)-S_1(x)+x_c$. Every sum needed under the uniform and ignorant hosts therefore reduces to a short sum over the values of these statistics,
\begin{equation}\label{eq:suffstat}
\sum_{x:\,x_R=0,\,x_s=1}p_\theta(x)\,f\{N_c(x)\}=\mathcal{Z}(\theta)^{-1}\sum_{a,b,j}T_{Rs}(a,b,j)\,e^{\alpha a+\beta b}f(n-1-a+j),
\end{equation}
where $T_{Rs}(a,b,j)$ counts the configurations with $x_R=0$, $x_s=1$, $S_1=a$, $S_2=b$ and $x_c=j$, and $f$ is the function of $N_c$ that the quantity requires (for example $f(N)=1/N$ for the uniform host). The table $T$ is built once, in a single pass over all configurations, after which each evaluation at a new $\theta$ is a matrix--vector product; this makes it cheap to calibrate $\alpha$ by root finding at each point of a $45\times49$ grid in the $(\rho,\beta)$ plane. The kernel, proximal and distal hosts also depend on the number of empty vertices at each distance from $c$. For them we compute directly, for all pairs $(R,s)$ at once, the joint probabilities $A_{Rs}=\sum_x p_\theta(x)q(R\mid x,c)x_s$ that the host opens $R$ and $s$ holds a prize, and the probabilities $P_R=\sum_xp_\theta(x)q(R\mid x,c)$ that the host opens $R$, as matrix products over blocks of $2^{20}$ configurations. Posteriors then follow as $\pi_s=A_{Rs}/P_R$, and the win probability of any decision rule $s(R)$ is $\sum_RA_{R,s(R)}$. Numerical checks of both routes are reported in Appendix~S1 of the Supporting Information.

\label{sec:gibbs}On larger domains enumeration is infeasible, and we sample from the posterior~\eqref{eq:posterior} directly. We work with sector-level games, in which the cells of a lattice are grouped into sectors and the host reveals $m\ge1$ empty sectors other than the player's sector $c$; an admissible region is thus a union of $m$ sectors. A uniform host chooses one of the $\binom{N_c(x)}{m}$ possible $m$-subsets of the $N_c(x)$ empty sectors with equal probability, so that $q_{\mathrm U}(R\mid x,c)=\mathbf{1}(x_R=0)\big/\binom{N_c(x)}{m}$. A proximal host opens the $m$ empty sectors nearest to $c$, breaking ties at random. If $d^\star$ denotes the largest distance among the revealed sectors and $m^\star$ the number of revealed sectors at that distance, his protocol is
\[
q_{\mathrm P}(R\mid x,c)=\mathbf{1}(x_R=0)\,\mathbf{1}(x\in\mathcal{O})\Big/\binom{E_{d^\star}(x)}{m^\star},
\]
where $\mathcal{O}$ is the event that every unrevealed sector at distance less than $d^\star$ is occupied, which must hold for the host to have reached distance $d^\star$, and $E_{d^\star}(x)$ is the number of empty sectors at distance $d^\star$, among which he chose $m^\star$ at random. Between these extremes, a kernel host who reveals $m$ sectors at once chooses an $m$-subset of the empty sectors with probability proportional to the product of the kernel weights of its members,
\begin{equation}\label{eq:cps}
q_\lambda(R\mid x,c)=\mathbf{1}(x_R=0)\,\frac{\prod_{k\in R}\kappa_\lambda(k,c)}{e_m\{\mathcal{E}_c(x)\}},\qquad e_m(\mathcal{E})=\sum_{S\subseteq\mathcal{E},\,|S|=m}\ \prod_{k\in S}\kappa_\lambda(k,c),
\end{equation}
where $\mathcal{E}_c(x)$ is the set of empty sectors other than $c$ and $e_m$ is the elementary symmetric polynomial of degree $m$. For $m=1$ this is the kernel host~\eqref{eq:kernel}; $\lambda=0$ gives the uniform host and $\lambda\to+\infty$ the proximal one. Model~\eqref{eq:cps} is the conditional Poisson sampling design of survey sampling \citep{Hajek1964, ChenDempsterLiu1994}, and it is monotone because $e_m$ increases with the set of empty sectors.

In all three cases the selection weight changes only when a single-site update changes whether a sector is empty, which makes an exact single-site Gibbs sampler possible. Consider a cell $v$ in an unrevealed sector $b\neq c$, let $\nu_v$ be the number of occupied neighbours of $v$, and suppose that all other cells of $b$ are empty. Setting $x_v=1$ then makes $b$ occupied and reduces $N_c$ by one, and under the uniform host the full conditional distribution of $X_v$ becomes
\begin{equation}\label{eq:gibbs}
\operatorname{logit}P(X_v=1\mid x_{-v},\mathcal{D})=\alpha_v+\beta(2\nu_v-\deg v)+\log\frac{N^{-}+1}{N^{-}+1-m},
\end{equation}
where $N^{-}$ is the number of empty sectors other than $b$ and $c$. The first two terms are the usual autologistic full conditional. The last, always positive, is the local form of the Monty Hall effect: it is the log-ratio of the probabilities that the host would have chosen the observed sectors with $b$ occupied and with $b$ empty, and it rewards occupying $b$ because a host with one more empty sector to choose from would have been less likely to pick the sectors he did pick. If another cell of $b$ is already occupied, the emptiness of $b$ does not depend on $x_v$ and the update is the ordinary autologistic one. Under the proximal host, sectors closer than $d^\star$ are constrained to be occupied, so that a cell which is the only occupied one in such a sector is held at one, and sectors at distance $d^\star$ receive the analogous correction with $E_{d^\star}$ and $m^\star$ in place of $N^-$ and $m$. Cells of revealed sectors are fixed at zero throughout. Under the kernel host~\eqref{eq:cps} the last term of~\eqref{eq:gibbs} becomes $\log[1+\kappa_\lambda(b,c)\,e_{m-1}(\mathcal{E}^{-})/e_m(\mathcal{E}^{-})]$, with $\mathcal{E}^{-}$ the empty sectors other than $b$ and $c$, and the polynomials for all $b$ follow from prefix and suffix recursions. The naive analyst corresponds to dropping the selection terms and constraints, that is, the last term of~\eqref{eq:gibbs} and its proximal and kernel analogues. The sampler applies with free or periodic boundaries and covariate-dependent main effects, and we validated it against brute-force enumeration on small lattices, for every protocol, both boundary conditions and both parametrisations of the field, where the largest absolute error in posterior marginals was of order $10^{-3}$ and decreased at the Monte Carlo rate as the run length grew (Appendix~S1). Posterior marginals, and the decisions based on them, are estimated with Monte Carlo error, which we monitor with rank-normalised split $\widehat R$ and effective sample sizes \citep{Vehtari2021} from multiple chains with dispersed starts, for sector indicators and for the numbers of occupied cells and sectors (Appendices~S1 and~S2).

\label{sec:estimation}In applications the parameters $\theta=(\bm{\gamma},\beta)$ must be estimated from a map of the targets that are already known, which is the usual situation in exploration and survey work. The difficulty is the normalising constant $\mathcal{Z}(\theta)$ in~\eqref{eq:autologistic}, which makes the likelihood intractable. Maximum pseudo-likelihood \citep{Besag1974} avoids the constant but can be markedly inefficient under strong dependence. We therefore compute the maximum likelihood estimate by stochastic approximation \citep{Younes1988}. The method exploits the exponential-family form of~\eqref{eq:autologistic}, whose score is the difference between the observed sufficient statistics $T(x_{\mathrm{obs}})$, with $T=(\sum_v\bm{z}_vx_v,\ \sum_{\{u,v\}\in E}\mathbf{1}(x_u=x_v))$, and their expectation under $\theta$. That expectation is not available, but a single draw from a Gibbs chain run at the current parameter value is an unbiased approximation to it. Starting from the pseudo-likelihood estimate, a persistent chain $x^{(t)}$ is advanced by a few sweeps under $\theta^{(t)}$ and the parameter is updated by
\[
\theta^{(t+1)}=\theta^{(t)}+a_t\,\widehat{\mathcal{I}}^{-1}\{T(x_{\mathrm{obs}})-T(x^{(t)})\},
\]
a noisy Newton step in which $\widehat{\mathcal{I}}$ is a Monte Carlo estimate of the covariance of $T$, that is, of the Fisher information, at the starting value, and $a_t\downarrow0$ is a decreasing gain. The final estimate is the average of the second half of the iterates \citep{PolyakJuditsky1992}, and standard errors are obtained from the Fisher information re-estimated at the estimate. Convergence is checked by verifying that the simulated mean of $T$ under $\widehat\theta$ matches $T(x_{\mathrm{obs}})$, which is the likelihood equation. The algorithmic settings, the iterates, and the Monte Carlo error of the estimate over independent replications of the whole procedure are reported in Appendix~S2. All computations were carried out in Python with NumPy, SciPy and Numba, and code reproducing every result is provided in the Supporting Information.

\section{Exact results on the lattice}\label{sec:exact}

All results in this section are exact up to floating-point error and refer to the $5\times5$ torus described in Section~\ref{sec:computation}, with the player at the centre and single-vertex revelations. Unless stated otherwise the prevalence is $\rho=0.3$, and for each $\beta$ the main effect $\alpha(\beta;\rho)$ is calibrated to keep it there; for example, $\alpha(0.6)=-0.140$. As a point of reference, the Ising model on the infinite square lattice with agreement interaction $\beta$ has its critical point at $\beta_c=\log(1+\sqrt2)\approx0.881$ \citep{Onsager1944}. On the small torus there is no sharp transition, but for $\beta$ beyond about $0.9$ the field is close to globally constant.

\subsection{Contagion, selection and the decision to switch}\label{sec:anatomy}

\begin{figure}[t]
\centering
\includegraphics[width=\textwidth]{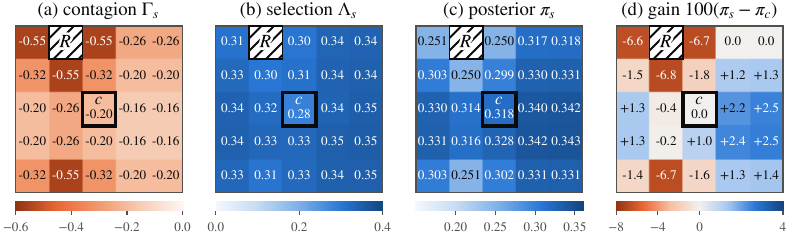}
\caption{One revelation under the uniform host ($5\times5$ torus, $\rho=0.3$, $\beta=0.6$, $R$ at distance three from $c$, exact). (a) Contagion term $\Gamma_s$. (b) Selection term $\Lambda_s$. (c) Posterior $\pi_s$. (d) Gain from switching, $100(\pi_s-\pi_c)$ percentage points. The lattice is periodic: cells on opposite edges of each map are neighbours.}\label{fig:anatomy}
\end{figure}

Figure~\ref{fig:anatomy} dissects a single revelation under the uniform host with $\beta=0.6$, in which the host opens the vertex $R$ at distance three from $c$. Panel~(a) shows the contagion term $\Gamma_s$ of~\eqref{eq:gamma}. It is negative everywhere, as Theorem~\ref{thm:fkg} requires, and it fades with distance from $R$: it equals $-0.55$ on the four neighbours of $R$, lies between $-0.26$ and $-0.32$ at distance two and reaches $-0.16$ at distance four. Panel~(b) shows the selection term $\Lambda_s$ of~\eqref{eq:lambda}. It is positive everywhere, between $0.28$ and $0.35$, and much flatter than the contagion term, because the host's freedom of choice depends on the total number of empty vertices on the graph rather than on the neighbourhood of $R$; only a mild deficit near $R$ is visible. Panels~(c) and~(d) show the resulting posterior and the gain from switching to each vertex instead of staying.

The resulting picture resembles neither the classical game nor a naive spatial update. Staying is better than switching to $11$ of the $23$ available alternatives, namely the four neighbours of $R$ and seven of the eight vertices at distance two. The neighbours of $R$ have $\pi_s\approx0.250$ against $\pi_c=0.318$, a loss of about $6.7$ percentage points, while switching to the far side of the lattice gains up to $2.5$ points. The player's own vertex is pushed above the prior, from $0.300$ to $0.318$, because the selection term at $c$, $+0.28$ on the log-odds scale, outweighs the contagion that reaches it, $-0.20$.

\begin{figure}[t]
\centering
\includegraphics[width=\textwidth]{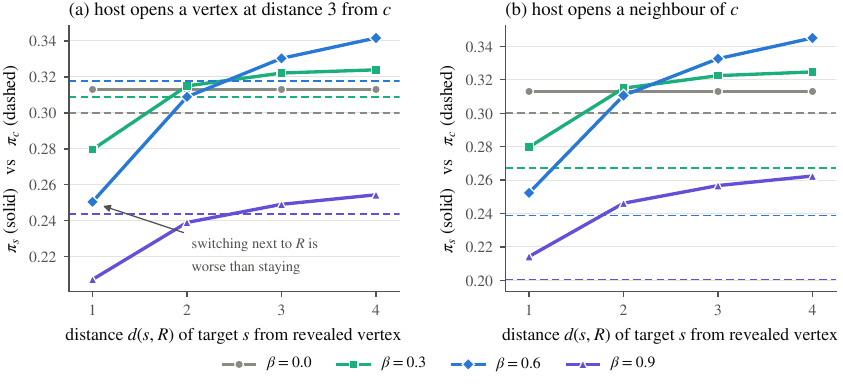}
\caption{Posterior prize probability of a switching target by distance from the revealed vertex (solid) and probability of winning by staying (dashed); $\rho=0.3$, uniform host, exact. The host opens a vertex (a) at distance three from $c$ and (b) adjacent to $c$.}\label{fig:bydistance}
\end{figure}

\label{sec:phase}Figure~\ref{fig:bydistance} summarises the posterior as a function of the distance $d(s,R)$ between the switching target and the revealed vertex, for four levels of dependence. Under independence ($\beta=0$) every unopened vertex has posterior $0.313$, in exact agreement with~\eqref{eq:indep} for $n=25$, and switching anywhere beats staying, as Corollary~\ref{cor:indep} guarantees. As soon as $\beta>0$ the profile tilts: vertices near $R$ fall below the dashed line that marks the value of staying, and vertices far from $R$ rise above it. With $\beta=0.6$ the posterior climbs from $0.250$ at distance one to $0.342$ at distance four, while staying yields $0.318$. Panel~(b) shows the complementary situation in which the host opens a neighbour of $c$. Contagion now reaches the player directly, staying drops to $0.239$ at $\beta=0.6$, and switching away from the revealed vertex becomes strongly advisable. The optimal action is therefore not to switch, but to switch away from the revelation.

\begin{figure}[t]
\centering
\includegraphics[width=\textwidth]{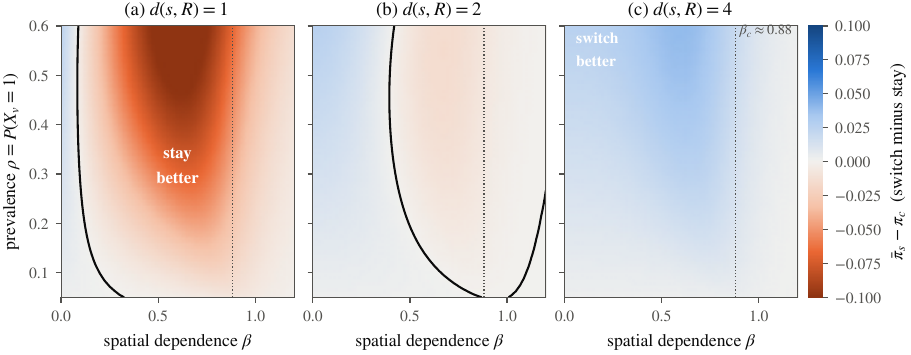}
\caption{Gain from switching, $\bar\pi_s-\pi_c$, to targets at distance (a) one, (b) two and (c) four from the revealed vertex, over prevalence and dependence (uniform host, $R$ at distance three from $c$, exact). Orange: staying is better; blue: switching is better. Black curve: zero contour; dotted line: infinite-lattice critical value.}\label{fig:phase}
\end{figure}

Figure~\ref{fig:phase} maps the gain from switching, $\bar\pi_s-\pi_c$, across the prevalence--dependence plane, with $R$ at distance three from $c$ and $\bar\pi_s$ the average posterior over targets at a given distance from $R$. Three regimes emerge. For targets adjacent to $R$ (panel~a), switching is worse than staying on $89\%$ of the grid; the dependence at which the reversal sets in lies between $\beta=0.10$ and $\beta=0.33$, depending on $\rho$, so that even weak spatial association suffices. The largest loss, $11.6$ percentage points, occurs at $\rho=0.6$ and $\beta\approx0.63$. For targets at distance two (panel~b) the sign depends on both parameters, and the reversal is confined to moderate and strong dependence ($57\%$ of the grid). For targets at the maximal distance of four (panel~c), switching is better than staying everywhere on the grid, by up to $3.9$ points. The reversal is strongest at intermediate rather than extreme dependence, because when $\beta$ is very large the field is nearly constant on the torus, a single empty vertex makes every vertex nearly empty and all options become equally poor. The reversal is also more pronounced at higher prevalence, where the informed host is less constrained and his choice carries less selection information relative to the contagion it triggers. The reversal region is almost identical for a revealed vertex at distance two from $c$ and absent when $R$ is adjacent to $c$, whose own vertex then bears the strongest contagion; on a lattice with free boundary the same qualitative pattern holds (Appendix~S1.4).

\subsection{The role of the protocol}\label{sec:protocols}

\begin{figure}[t]
\centering
\includegraphics[width=\textwidth]{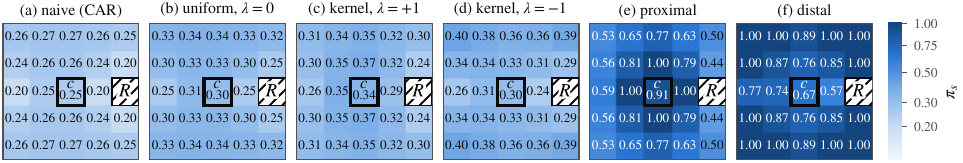}
\caption{One observation, six protocols. Posterior prize probabilities after the host opens the hatched vertex $R$, two steps from $c$, under (a) naive conditioning or an ignorant host, (b) the uniform host, (c, d) kernel hosts with $\lambda=1$ and $\lambda=-1$, (e) the proximal and (f) the distal host ($5\times5$ torus, $\rho=0.3$, $\beta=0.6$, exact). The lattice is periodic: cells on opposite edges of each map are neighbours.}\label{fig:protocols}
\end{figure}

Figure~\ref{fig:protocols} fixes the prior ($\rho=0.3$, $\beta=0.6$) and a single observation, an empty vertex $R$ two steps to the right of $c$, and varies only the protocol that is assumed to have produced it. The differences are striking. The naive posterior (panel~a), which is also the correct posterior under the ignorant host, lowers every probability: the player's own vertex falls to $0.249$ and no vertex exceeds $0.268$. The uniform host (panel~b) lifts the whole map, to values between $0.248$ and $0.343$, with $\pi_c=0.304$. The kernel hosts (panels~c and~d) tilt it. A host who prefers nearby vertices ($\lambda=1$) concentrates probability around $c$ ($\pi_c=0.338$), because opening a vertex at distance two suggests that the closer vertices were occupied; a host who prefers distant vertices ($\lambda=-1$) concentrates it on the far side of the torus, up to $0.404$. In the proximal limit (panel~e) Theorem~\ref{thm:omission} takes over: the four neighbours of $c$ are occupied with certainty, and the attractive interaction propagates this to the player's own vertex, whose posterior rises to $0.906$. In the distal limit (panel~f) the twelve vertices farther from $c$ than $R$ are certain, and $\pi_c=0.668$. The same empty vertex is therefore consistent with posteriors at the player's vertex ranging from $0.25$ to $0.91$, depending solely on how the host is assumed to have chosen it.

\begin{figure}[t]
\centering
\includegraphics[width=\textwidth]{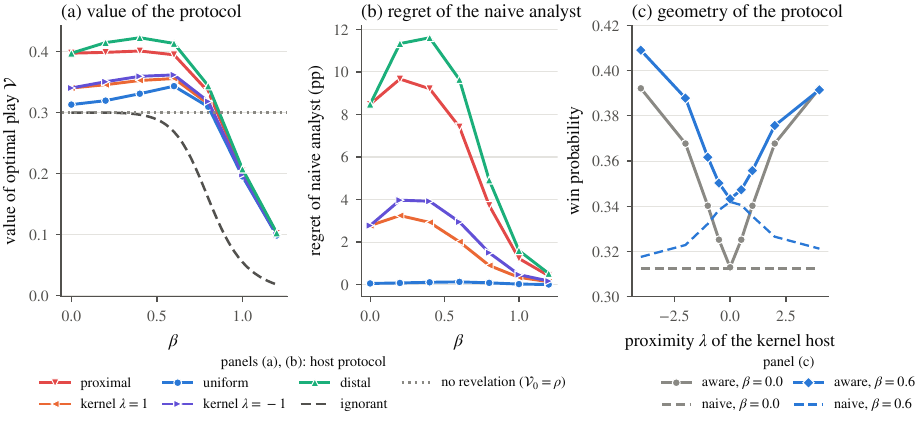}
\caption{Value of the revelation ($5\times5$ torus, $\rho=0.3$, exact, all values conditional on an empty revelation). (a) Value $\mathcal{V}$ of the protocol; dashed: ignorant host; dotted: no revelation. (b) Regret of the naive analyst (percentage points). (c) Win probability of the aware and naive analysts against the proximity parameter $\lambda$ of the kernel host.}\label{fig:value}
\end{figure}

\label{sec:value}These differences translate directly into decisions, which we measure with the quantities defined in Section~\ref{sec:model}, all conditional on an empty revelation. Figure~\ref{fig:value}(a) reports the value $\mathcal{V}$ of the protocol. Without a revelation the best decision is worth $\mathcal{V}_0=\rho=0.3$. Under the uniform host the disclosure adds $1.3$ percentage points under independence, in line with~\eqref{eq:indep}, and $4.3$ points at $\beta=0.6$. Distance-dependent protocols are far more informative: at $\beta=0.6$ the kernel hosts give $0.356$ ($\lambda=1$) and $0.362$ ($\lambda=-1$), the proximal host $0.395$ and the distal host $0.413$. For $\beta\ge1$ every informed value falls below $\rho$: an informed host can move only if some vertex is empty, and under strong dependence this implies that most vertices are empty, as part~(b) of Theorem~\ref{thm:reversal} anticipates. The ignorant host provides the contrast: its value is below $\rho$ for every $\beta>0$ ($0.268$ at $\beta=0.6$), so the same observation is good news when it comes from an informed host at moderate dependence and bad news when it comes from an ignorant one.

Panel~(b) of Figure~\ref{fig:value} shows the regret of the naive analyst, the loss in win probability from using $P_\theta(\cdot\mid X_R=0)$ instead of the correct posterior. Under the uniform host the regret is negligible, at most $0.13$ points, because the naive and correct posteriors differ mainly by a common upward shift and therefore rank the vertices in a similar order, as Corollary~\ref{cor:ranking} predicts when the selection term is nearly constant across vertices. Under the distance-dependent hosts the regret is large, up to $3.3$ points ($\lambda=1$), $4.0$ points ($\lambda=-1$), $9.7$ points (proximal) and $11.6$ points (distal), and it peaks at moderate dependence. Panel~(c) varies the proximity parameter continuously: under dependence a distal host is more informative than a proximal one, and the naive analyst does worst exactly where the protocol is most informative.

\label{sec:validation}Finally, Table~\ref{tab:misspec} considers every combination of true and assumed protocol at $\beta=0.6$. The diagonal entries, in which the player assumes the correct protocol, are optimal by construction, and two patterns stand out away from the diagonal. Assuming the wrong direction of a distance-dependent protocol is worse than doing nothing: a player who assumes a distal host when the host is proximal wins with probability $0.297$, and one who assumes a proximal host when it is distal wins with probability $0.296$, both below the $0.299$ obtained by staying. Assuming the right direction with the wrong strength, on the other hand, is nearly harmless: decisions computed for the kernel host with $\lambda=1$ are optimal against the proximal host ($0.395$), and those computed for $\lambda=-1$ are optimal against the distal host ($0.413$). In practice, then, the qualitative character of the disclosure rule matters more than its exact parameters. A Monte Carlo replay of $2\times10^5$ games reproduces these win probabilities and confirms that the protocol-aware posteriors are calibrated, whereas the naive ones are too low (Appendix~S1 and Figure~S1).

\begin{table}[t]
\centering
\caption{Win probability under an assumed protocol (columns) when the true protocol is the row ($5\times5$ torus, $\rho=0.3$, $\beta=0.6$, exact, conditional on an empty revelation; under the ignorant host this event has probability $0.70$).}\label{tab:misspec}
\small
\begin{tabular}{@{}lccccccc@{}}
\toprule
 & \multicolumn{6}{c}{Assumed protocol} & \\
\cmidrule(lr){2-7}
True protocol & I (naive) & U & K$_{+1}$ & K$_{-1}$ & P & D & Stay\\
\midrule
Ignorant (I) & $0.268$ & $0.268$ & $0.262$ & $0.259$ & $0.243$ & $0.242$ & $0.245$\\
Uniform (U) & $0.342$ & $0.343$ & $0.332$ & $0.331$ & $0.308$ & $0.309$ & $0.299$\\
Kernel, $\lambda=1$ & $0.336$ & $0.325$ & $0.356$ & $0.314$ & $0.336$ & $0.299$ & $0.299$\\
Kernel, $\lambda=-1$ & $0.332$ & $0.347$ & $0.317$ & $0.362$ & $0.299$ & $0.342$ & $0.299$\\
Proximal (P) & $0.321$ & $0.311$ & $0.395$ & $0.307$ & $0.395$ & $0.297$ & $0.299$\\
Distal (D) & $0.317$ & $0.333$ & $0.309$ & $0.413$ & $0.296$ & $0.413$ & $0.299$\\
\bottomrule
\end{tabular}
\end{table}

\section{Simulation study: sector search with an informed discloser}\label{sec:case}

We now move to a domain large enough to resemble a search problem: a $24\times24$ periodic lattice of cells, partitioned into $64$ square sectors of $3\times3$ cells. Targets follow~\eqref{eq:autologistic} with $(\alpha,\beta)=(-0.55,0.7)$, which produces sparse clusters, with cell prevalence $0.061$ and sector occupancy probability $0.367$, so that on average $23.5$ sectors contain a target. A searcher is assigned a starting sector $c$, drawn at random in each replication, and receives from a better-informed party a report listing $m=16$ empty sectors. The uniform discloser chooses them at random; the proximal discloser reports the $16$ empty sectors nearest to the searcher, as a coordinator minimising travel would, with Manhattan distances on the $8\times8$ torus of sectors.

Each replication draws a true field from the prior ($1{,}500$ Gibbs sweeps), applies the protocol and hands the report to four analysts, who rank the $48$ unrevealed sectors. The protocol-aware analyst uses the correct prior and protocol, and hence the exact posterior~\eqref{eq:posterior}; the naive analyst uses the correct prior but conditions only on the reported sectors being empty; the protocol-aware independence analyst uses the correct protocol with an independent prior of the same prevalence, which isolates the role of dependence; and the fourth analyst orders sectors at random. Posteriors are estimated with the sampler of Section~\ref{sec:gibbs} ($500$ burn-in and $3{,}000$ retained sweeps, started away from the truth), over $2{,}000$ replications under the uniform and $1{,}000$ under the proximal discloser. We record whether the first sector searched is occupied, which is the switching decision of the classical game, the number of searches until the first detection, the detection curve and the Brier and logarithmic scores of the sector probabilities. The first hit is what the Bayes decision maximises, whereas the scores assess the whole vector of probabilities; by Corollary~\ref{cor:ranking} the two can disagree. Comparisons are paired: first hits with exact McNemar tests, and scores and the mean proportion of occupied sectors found in the first $20$ searches (AUC$_{20}$) with paired $t$ intervals.

\begin{figure}[!tbp]
\centering
\includegraphics[width=\textwidth]{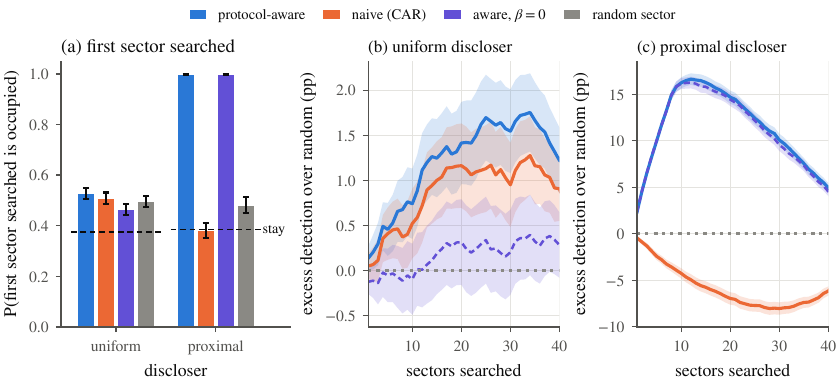}
\caption{Simulation study. (a) First-hit probability by discloser and analyst, with 95\% intervals; dashed: staying. (b, c) Excess fraction of occupied sectors found relative to random search, with pointwise 95\% bands.}\label{fig:caseperf}
\end{figure}

Table~\ref{tab:case} and Figure~\ref{fig:caseperf} summarise the results. A searcher who stays in the assigned sector finds a target with probability $0.376$ (uniform) or $0.385$ (proximal), close to the prior occupancy. Under the uniform discloser any reasonable switch raises this to about $0.50$, because removing $16$ empty sectors concentrates the occupied ones among the remaining $48$: the classical Monty Hall effect at sector level.

Under the uniform discloser the differences between analysts are small in decision terms. The first-hit probabilities are $0.528$, $0.509$, $0.465$ and $0.495$ in the order above; the protocol-aware and naive analysts do not differ significantly (McNemar $p=0.13$), although the former beats random search ($p=0.03$). The differences are clear in probabilistic terms and along the search path. The naive analyst's Brier score is higher by $0.020$ (paired 95\% interval $0.019$ to $0.021$), as the downward bias of Theorem~\ref{thm:fkg}(iii) predicts, while the two analysts rank the sectors similarly (mean Spearman correlation $0.86$ in the additional replications described below), as Corollary~\ref{cor:ranking} leads one to expect when the selection term is nearly constant; and the protocol-aware analyst finds more occupied sectors in the first $20$ searches (AUC$_{20}$ difference $0.0022$, 95\% interval $0.0009$ to $0.0035$). The independence analyst, who ranks sectors next to the report too highly, has a higher Brier score (by $0.008$) and a first pick no better than a random one ($p=0.06$).

Under the proximal discloser the picture changes completely. By Theorem~\ref{thm:omission} every unreported sector closer to the searcher than the farthest reported one must be occupied, and the protocol-aware analyst exploits this: the first sector searched is occupied in $99.8\%$ of replications. The naive analyst sees a ring of empty sectors around the searcher, infers that the neighbourhood is barren and searches elsewhere. Its first pick succeeds with probability $0.382$, no better than staying and significantly worse than random ($0.482$; $p<0.001$), and its detection curve falls below random search (AUC$_{20}$ difference $-0.042$, 95\% interval $-0.046$ to $-0.037$). The independence analyst performs almost as well as the fully correct one (first hit $0.998$ for both), although the full model has a significantly better Brier score (difference $0.0039$, 95\% interval $0.0032$ to $0.0045$): when the protocol leaks hard constraints, getting the protocol right matters far more than getting the dependence right. Figure~S2 of the Supporting Information shows one replication in detail. This success is a logical consequence of the protocol rather than evidence for the autologistic model, as the performance of the independence analyst shows, and we treat the proximal discloser as a limiting benchmark.

\begin{figure}[t]
\centering
\includegraphics[width=\textwidth]{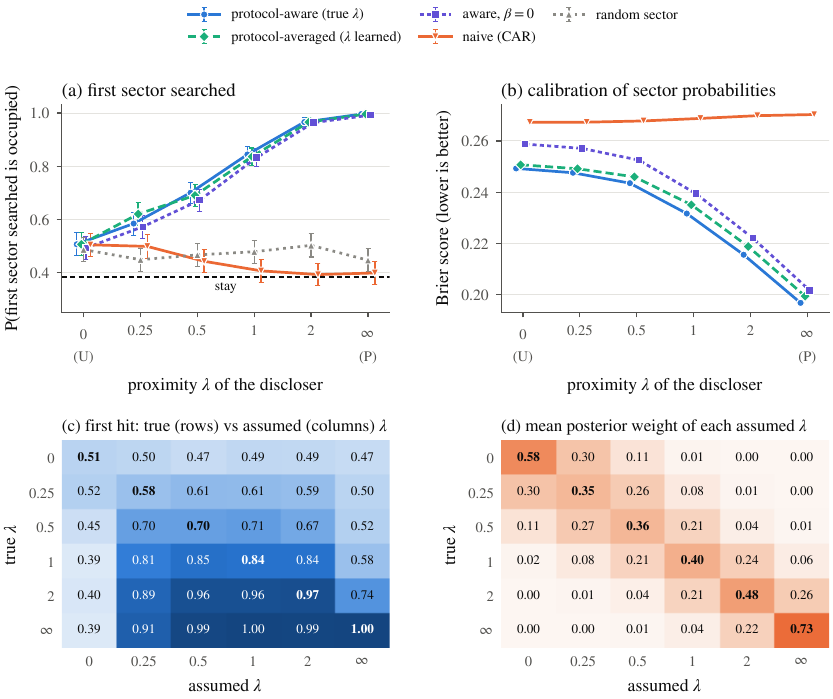}
\caption{Disclosers of increasing proximity $\lambda$ ($24\times24$ torus, $64$ sectors, $16$ reported, $500$ replications sharing fields and starting sectors). (a) First-hit probability with 95\% intervals. (b) Brier score. (c) First hit when the posterior assumes the column value of $\lambda$ and the discloser follows the row value. (d) Mean posterior weight of each assumed $\lambda$ given the disclosure; diagonal in bold.}\label{fig:intensity}
\end{figure}

To study disclosers between these extremes we drew $500$ further fields and starting sectors and generated, for each, disclosures from the kernel discloser~\eqref{eq:cps} with $\lambda\in\{0,0.25,0.5,1,2\}$ and from the proximal one, so that the six protocols are compared on the same fields. Each disclosure was analysed under every assumed $\lambda$ on this grid and by a protocol-averaged analyst who weights the six posteriors by the marginal likelihood of the report, estimated by bridge sampling (Appendix~S1.6). Figure~\ref{fig:intensity} and Table~S2 give the results. As $\lambda$ grows from $0$ to $2$ the first search of the protocol-aware analyst succeeds with probability $0.51$, $0.58$, $0.70$, $0.84$ and $0.97$, and $0.996$ under the proximal discloser, whereas the naive analyst falls from $0.50$ to $0.39$, below random search for $\lambda\ge1$ (significantly so for $\lambda=1$ and $2$, $p=0.03$ and $p<0.001$). The gain is already large far from the deterministic limit ($0.26$ at $\lambda=0.5$, McNemar $p<10^{-16}$), the protocol-aware posterior is the better calibrated under every protocol, and its ranking, close to the naive one under the uniform discloser, becomes unrelated to it for $\lambda\ge0.5$. The averaged analyst comes within $0.01$ of the protocol-aware one for every $\lambda$, and the posterior weights concentrate on the true value and its neighbours (Figure~\ref{fig:intensity}d). The misspecification matrix refines Table~\ref{tab:misspec}: underestimating the proximity, for example assuming a uniform discloser when $\lambda\ge0.5$, is no better than the naive analysis, but overestimating it is worse, because assuming the proximal rule for a finite preference turns likely constraints into certainties, lowering the first hit to between $0.47$ and $0.74$ and raising the Brier score to between $0.26$ and $0.49$.

Table~S3 repeats the comparison for $m\in\{8,32\}$, for weaker ($\beta=0.4$) and stronger ($\beta=0.85$) dependence at the same prevalence, and for doubled prevalence, under the uniform, kernel ($\lambda=1$) and proximal disclosers ($400$ replications each). The pattern holds in all fifteen settings: under the uniform discloser the first hits of the protocol-aware and naive analysts never differ significantly ($p\ge0.16$) while the protocol-aware Brier score is lower in $68\%$ to $96\%$ of replications, and under the kernel discloser the protocol-aware first hit is between $0.69$ and $0.99$ against $0.42$ to $0.67$ ($p<10^{-12}$ in every setting).

\begin{table}[t]
\centering
\caption{Simulation study ($24\times24$ torus, $64$ sectors, $16$ reported empty). Means with 95\% half-widths. First hit: probability that the first sector searched is occupied (staying: $0.376$ uniform, $0.385$ proximal). Searches: sectors searched until the first detection. Brier and log scores over unrevealed sectors (lower is better).}\label{tab:case}
\small
\begin{tabular}{@{}llcccc@{}}
\toprule
Discloser & Analyst & First hit & Searches & Brier & Log score\\
\midrule
Uniform & Protocol-aware & $0.528\,(0.022)$ & $1.94\,(0.06)$ & $0.2493\,(0.0002)$ & $0.6918\,(0.0004)$\\
 ($2{,}000$ reps) & Naive (CAR) & $0.509\,(0.022)$ & $1.99\,(0.06)$ & $0.2694\,(0.0012)$ & $0.7340\,(0.0024)$\\
 & Aware, $\beta=0$ & $0.465\,(0.022)$ & $2.13\,(0.07)$ & $0.2570\,(0.0006)$ & $0.7074\,(0.0012)$\\
 & Random & $0.495\,(0.022)$ & $2.07\,(0.07)$ & -- & --\\
\midrule
Proximal & Protocol-aware & $0.998\,(0.003)$ & $1.00\,(0.00)$ & $0.1969\,(0.0016)$ & $0.5569\,(0.0040)$\\
 ($1{,}000$ reps) & Naive (CAR) & $0.382\,(0.030)$ & $2.56\,(0.12)$ & $0.2729\,(0.0017)$ & $0.7417\,(0.0034)$\\
 & Aware, $\beta=0$ & $0.998\,(0.003)$ & $1.00\,(0.01)$ & $0.2008\,(0.0014)$ & $0.5651\,(0.0037)$\\
 & Random & $0.482\,(0.031)$ & $2.00\,(0.08)$ & -- & --\\
\bottomrule
\end{tabular}
\end{table}

\section{Application: gold deposits in the Murchison region}\label{sec:application}

\subsection{Data and model}\label{sec:murch_data}

The Murchison data record $255$ gold deposits and occurrences, of all sizes, in a $330\times400$\,km region of Western Australia, together with the mapped geological faults and the extent of greenstone bedrock \citep{WatkinsHickman1990, FoxallBaddeley2002}. They are a standard benchmark for mineral prospectivity analysis, whose aim is to predict where deposits are likely from more easily observed geology \citep{Baddeley2018}; gold occurs only in greenstone, and deposits concentrate near faults. We use the version distributed with the R package \texttt{spatstat.data} \citep{BaddeleyRubakTurner2015}.

Exploration is organised in licence blocks, and information about which blocks are barren is routinely passed from one party to another, for example when a company relinquishes part of a tenement after drilling it. We therefore cast the region as a lattice of $51\times42$ cells of side $7.8$\,km, grouped into $238$ sectors of $3\times3$ cells. A cell is occupied if it contains at least one deposit: $125$ cells and $57$ sectors are occupied. The prize field is the autologistic model~\eqref{eq:autologistic} with free boundary and covariate main effects
\[
\alpha_v=\gamma_0+\gamma_1\,g_v+\gamma_2\log(1+f_v),
\]
where $g_v$ is the fraction of cell $v$ covered by greenstone and $f_v$ the distance in kilometres from the cell centre to the nearest fault. The covariates describe where deposits are geologically plausible, and $\beta$ captures the clustering that they do not explain. The resolution was chosen by a sector-level predictive check: at $5$\,km the model reproduces cell-level counts but overpredicts the number of occupied sectors, whereas at $7.8$\,km both are reproduced (Appendix~S2).

Table~\ref{tab:murch_est} reports the Monte Carlo maximum likelihood estimates (Section~\ref{sec:estimation}), with the pseudo-likelihood and independence ($\beta=0$) estimates for comparison. The dependence parameter is clearly positive, $\widehat\beta=0.51$ (standard error $0.08$), and ignoring it inflates the covariate effects. Simulations from the fitted model reproduce the observed number of occupied cells ($125$; simulated 95\% interval $102$--$153$), of adjacent occupied pairs ($95$; $66$--$131$) and of occupied sectors ($57$; $50$--$70$).

\begin{table}[t]
\centering
\caption{Murchison data: estimates (standard errors) of the covariate autologistic model. MCMLE standard errors from the inverse Fisher information, MPLE standard errors from $200$ parametric bootstrap replicates; the independence model is a logistic regression.}\label{tab:murch_est}
\small
\begin{tabular}{@{}lccc@{}}
\toprule
Parameter & MCMLE & MPLE & Independence\\
\midrule
Intercept $\gamma_0$ & $-0.30\,(0.35)$ & $-0.35\,(0.39)$ & $-1.73\,(0.32)$\\
Greenstone fraction $\gamma_1$ & $1.99\,(0.35)$ & $2.32\,(0.39)$ & $3.13\,(0.35)$\\
$\log(1+\text{fault distance})$ $\gamma_2$ & $-0.82\,(0.14)$ & $-0.82\,(0.15)$ & $-0.94\,(0.14)$\\
Dependence $\beta$ & $0.51\,(0.08)$ & $0.57\,(0.09)$ & --\\
\bottomrule
\end{tabular}
\end{table}

\subsection{Disclosure scenarios}

The analysis that follows is a retrospective experiment on the observed map rather than an out-of-sample validation: the same map is used to estimate the model and to evaluate the decisions. We hold the observed field fixed and ask what a searcher would have concluded from a disclosure. The searcher is assigned a starting sector $c$, taken in turn to be each of the $119$ sectors that contain some greenstone, and receives a report listing $45$ barren sectors, about a quarter of the empty ones, chosen either uniformly at random or as the $45$ empty sectors nearest to $c$. With three independent disclosures per starting sector there are $357$ scenarios per protocol. The protocol-aware, naive and protocol-aware independence analysts are defined as in Section~\ref{sec:case}, the last using the logistic regression fit, and a fourth analyst ranks sectors by their prior probability under the fitted model, using the covariates but not the report. Posteriors are computed with the sampler of Section~\ref{sec:gibbs} ($500$ burn-in and $2{,}500$ retained sweeps); multiple-chain diagnostics gave split $\widehat R\le1.002$ and bulk effective sample sizes above $5{,}600$ (Appendix~S2). Because all scenarios share one field, contrasts are assessed with a cluster bootstrap over starting sectors ($10{,}000$ replicates), so the intervals describe variability over starting sectors and disclosures, not sampling variability of the field; out-of-sample checks on new fields and on a held-out half of the region are reported at the end of the section.

\begin{figure}[t]
\centering
\includegraphics[width=\textwidth]{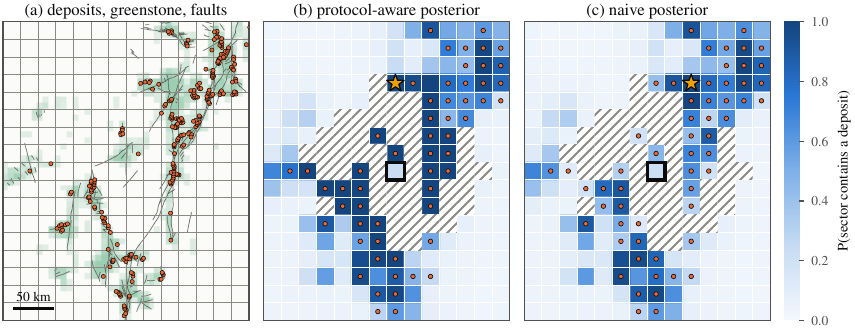}
\caption{Murchison application. (a) Deposits (dots), greenstone (green) and faults (lines), with the $238$ sectors. (b, c) One scenario under the proximal discloser, with the posterior of (b) the protocol-aware and (c) the naive analyst: framed sector $c$, hatched reported sectors, dots on deposit-bearing sectors, stars on first choices.}\label{fig:murch_maps}
\end{figure}

\begin{figure}[t]
\centering
\includegraphics[width=\textwidth]{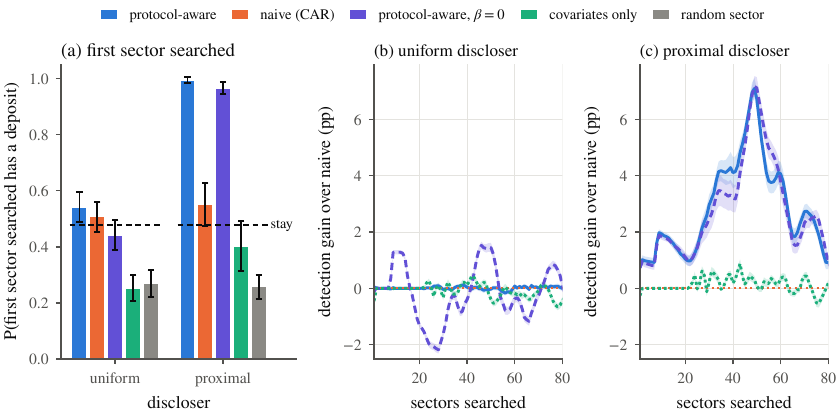}
\caption{Murchison scenarios. (a) First-hit proportion with 95\% intervals; dashed: staying. (b, c) Difference from the naive analyst in the share of remaining deposit-bearing sectors found, with pointwise 95\% cluster-bootstrap bands.}\label{fig:murch_perf}
\end{figure}

Table~\ref{tab:murch} and Figure~\ref{fig:murch_perf} summarise the results, and Figure~\ref{fig:murch_maps} shows one scenario. Staying finds a deposit in $47.9\%$ of scenarios. Under the uniform discloser the report adds little to the geology: the first sector of the protocol-aware analyst holds a deposit in $54.1\%$ of scenarios against $50.7\%$ for the naive analyst, a non-significant difference (95\% interval $-0.006$ to $0.073$), and the subsequent search orders are almost identical. The protocol-aware posterior is nevertheless better calibrated, with a lower Brier score in every one of the $357$ scenarios ($0.0908$ against $0.0942$; difference $0.0034$, 95\% interval $0.0033$ to $0.0035$). Ignoring dependence also hurts: the independence analyst has a higher Brier score (difference $0.0020$, interval $0.0018$ to $0.0022$) and finds fewer deposit-bearing sectors in the first $30$ searches.

Under the proximal discloser the omissions dominate. On average $18$ unreported sectors lie closer to $c$ than the farthest reported one, and by Theorem~\ref{thm:omission} each must contain a deposit. The first sector of the protocol-aware analyst holds a deposit in $99.4\%$ of scenarios, against $55.2\%$ for the naive analyst (difference $44.3$ points, 95\% interval $36.7$ to $52.1$). The advantage persists along the search path, peaking at $7.1$ percentage points after $49$ searches, and to locate half of the remaining deposit-bearing sectors the protocol-aware analyst needs on average $30.1$ searches against $32.3$. In the scenario of Figure~\ref{fig:murch_maps} the naive analyst assigns an average probability of $0.53$ to the $23$ sectors that the protocol makes certain, all of which contain deposits. As in the simulation study, the independence analyst comes close to the full analysis (first hit $96.6\%$).

Disclosers of finite proximity confirm the simulation results on the real field (Table~\ref{tab:murch_kernel}; $238$ further scenarios for each $\lambda\in\{0,0.25,0.5,1,\infty\}$, two per starting sector, each analysed under every assumed $\lambda$). The protocol-aware posterior has the lower Brier score in at least $99\%$ of scenarios for every $\lambda$, and its search path is more productive for every $\lambda>0$ (Found@30 between $0.483$ and $0.507$, against $0.476$ to $0.478$, all 95\% intervals above zero). The first choice improves markedly from $\lambda=1$ ($0.689$ against $0.534$, difference $0.155$ with interval $0.092$ to $0.218$); for smaller $\lambda$ first-hit differences are small and, as under the uniform discloser, depend on which of a few high-prospectivity sectors are reported. The report identifies the protocol well on this map: the mean posterior weight of the true $\lambda$ is between $0.89$ and $0.99$, and the protocol-averaged analyst matches the protocol-aware one in calibration and search path, though not always in the first choice ($0.647$ against $0.689$ at $\lambda=1$). Overestimating the proximity is again the costliest error: treating a finite-$\lambda$ discloser as proximal lowers Found@30 to between $0.15$ and $0.24$ and raises the Brier score to between $0.25$ and $0.69$ (Appendix~S2.8).

\label{sec:sensitivity}We checked how much these conclusions depend on the plug-in estimate and on the resolution. Averaging posteriors over $20$ draws of $\theta$ from the asymptotic normal distribution $N(\widehat\theta,\widehat{\mathcal{I}}^{-1})$, with $\beta$ truncated at zero, leaves the calibration and search-path results unchanged: the Brier advantage of the protocol-aware analysis is $0.0032$ under the uniform and $0.0210$ under the proximal discloser, and holds in every scenario. Under the proximal discloser the first-hit rates become $99.2\%$ and $49.0\%$; under the uniform discloser both fall to $44.0\%$, because the top-ranked sector is decided by small differences among a few high-prospectivity sectors, which is why we do not interpret first-hit differences under that protocol. On the $5$\,km lattice, where the model overpredicts sector occupancy, the calibration result under the uniform discloser reverses: the selection correction multiplies prior odds and so amplifies the overprediction, which is the practical reason for the sector-level predictive check (Appendix~S2). Finally, independent replications of the stochastic approximation show that the Monte Carlo error of $\widehat\theta$ is negligible (standard deviations below $2\%$ of the standard errors), and refitting the model in the standard parametrisation gives $\widehat\eta=1.03\approx2\widehat\beta$ and the same conclusions about the protocol (Appendices~S2.2 and~S2.7).

The retrospective experiment evaluates decisions on the map from which the model was estimated. We therefore checked the conclusions in two out-of-sample settings (Table~S7). First, we drew $40$ fields from the fitted model and played $320$ scenarios per protocol on them (uniform, kernel with $\lambda=0.5$, proximal), so that decisions are evaluated on realisations not used for estimation. On these fields the highest-prospectivity sectors are occupied with probability close to one and every analyst's first choice succeeded; the differences appear in calibration, where the protocol-aware Brier score was lower in $84\%$, $89\%$ and $99\%$ of scenarios (all 95\% intervals for the difference above zero), and along the search path under the kernel and proximal disclosers (Found@30 $0.454$ against $0.444$ and $0.479$ against $0.444$). For a geographical check we fitted the model separately to the western and eastern halves of the region and played the scenarios on each half with the parameters of the other. The halves differ ($\widehat\beta=0.67$ and $0.44$) and the transferred parameters misstate sector occupancy, yet the protocol-aware posterior remained better calibrated under every protocol (all Brier differences positive, with 95\% intervals above zero) and its first choice was better under the proximal discloser ($0.996$ against $0.962$). Under the uniform and kernel ($\lambda=0.5$) disclosers the naive first choice was as good or better ($0.941$ against $0.895$ for the latter), a deficit that disappears when the parameters come from the half being searched; it reflects the transfer of a misstated prior, which the selection correction amplifies, as in the $5$\,km analysis.

\begin{table}[t]
\centering
\caption{Murchison disclosure scenarios ($238$ sectors, $45$ reported barren, $357$ scenarios per protocol). First hit: staying gives $0.479$. Found@30: share of the remaining deposit-bearing sectors found in $30$ searches. Half: searches needed to find half of them. Brier and log scores: lower is better. The covariates-only first choice is the same sector in most scenarios, so its first hit reflects that sector (Appendix~S2.7).}\label{tab:murch}
\small
\begin{tabular}{@{}llccccc@{}}
\toprule
Discloser & Analyst & First hit & Found@30 & Half & Brier & Log score\\
\midrule
Uniform & Protocol-aware & $0.541$ & $0.477$ & $32.3$ & $0.0908$ & $0.317$\\
 & Naive (CAR) & $0.507$ & $0.478$ & $32.3$ & $0.0942$ & $0.317$\\
 & Aware, $\beta=0$ & $0.443$ & $0.462$ & $32.7$ & $0.0928$ & $0.329$\\
 & Covariates only & $0.252$ & $0.475$ & $31.9$ & $0.0938$ & $0.315$\\
 & Random & $0.269$ & $0.151$ & $97.4$ & -- & --\\
\midrule
Proximal & Protocol-aware & $0.994$ & $0.507$ & $30.1$ & $0.0716$ & $0.249$\\
 & Naive (CAR) & $0.552$ & $0.477$ & $32.3$ & $0.0929$ & $0.309$\\
 & Aware, $\beta=0$ & $0.966$ & $0.502$ & $30.4$ & $0.0739$ & $0.261$\\
 & Covariates only & $0.403$ & $0.480$ & $31.7$ & $0.0915$ & $0.304$\\
 & Random & $0.258$ & $0.156$ & $96.7$ & -- & --\\
\bottomrule
\end{tabular}
\end{table}

\begin{table}[t]
\centering
\caption{Murchison disclosure scenarios with disclosers of proximity $\lambda$ ($238$ sectors, $45$ reported barren, $238$ scenarios per value of $\lambda$). First hit for staying and for the protocol-aware (true $\lambda$), protocol-averaged, naive, protocol-aware independence and covariates-only analysts; Found@30 and Brier score as in Table~\ref{tab:murch}; $w$: mean posterior weight of the true $\lambda$.}\label{tab:murch_kernel}
\footnotesize
\setlength{\tabcolsep}{3pt}
\begin{tabular}{@{}lcccccccccccc@{}}
\toprule
 & \multicolumn{6}{c}{First hit} & \multicolumn{2}{c}{Found@30} & \multicolumn{3}{c}{Brier} & \\
\cmidrule(lr){2-7}\cmidrule(lr){8-9}\cmidrule(lr){10-12}
$\lambda$ & stay & aware & avg. & naive & $\beta{=}0$ & cov. & aware & naive & aware & avg. & naive & $w$\\
\midrule
$0$ (uniform) & $0.479$ & $0.546$ & $0.550$ & $0.471$ & $0.412$ & $0.218$ & $0.476$ & $0.477$ & $0.0914$ & $0.0914$ & $0.0948$ & $0.994$\\
$0.25$ & $0.479$ & $0.550$ & $0.550$ & $0.559$ & $0.534$ & $0.366$ & $0.483$ & $0.478$ & $0.0866$ & $0.0866$ & $0.0934$ & $0.949$\\
$0.5$ & $0.479$ & $0.555$ & $0.542$ & $0.521$ & $0.492$ & $0.353$ & $0.485$ & $0.476$ & $0.0834$ & $0.0835$ & $0.0936$ & $0.885$\\
$1$ & $0.479$ & $0.689$ & $0.647$ & $0.534$ & $0.714$ & $0.399$ & $0.492$ & $0.477$ & $0.0785$ & $0.0785$ & $0.0929$ & $0.972$\\
$\infty$ (proximal) & $0.479$ & $0.992$ & $0.979$ & $0.546$ & $0.987$ & $0.395$ & $0.507$ & $0.477$ & $0.0717$ & $0.0717$ & $0.0930$ & $0.995$\\
\bottomrule
\end{tabular}
\end{table}

\section{Discussion and concluding remarks}\label{sec:discussion}

The classical Monty Hall problem is usually summarised by a rule, ``always switch''. The spatial game shows that this rule is a special case of a more general principle: the protocol by which information is disclosed is part of the data. Once doors have a geometry and prizes are spatially associated, the same revelation lowers prize probabilities through contagion and raises them through selection, and the balance depends on where one looks. The correct rule becomes ``switch away from the revelation'' under a uniform host and ``search exactly where the host did not look'' under a proximal one. A reasoner who applies the classical rule mechanically can switch into the zone that the revelation has just made unlikely, and one who applies spatial updating without the protocol can abandon the zone that the revelation has just made certain.

The informed host is an extreme form of preferential sampling \citep{Diggle2010}: it observes the field only where it knows the outcome. When the selection mechanism is known, as it often is when disclosure follows an institutional rule, it can be written into the likelihood exactly, as in~\eqref{eq:posterior}, and the Gibbs update~\eqref{eq:gibbs} shows that this is cheap. Under attractive dependence and a monotone protocol, ignoring the selection biases prize probabilities downwards everywhere (Theorem~\ref{thm:fkg}), but it changes decisions substantially only when the protocol depends on geometry (Corollary~\ref{cor:ranking}). In search theory the classical update after unsuccessful search satisfies coarsening at random because detection depends only on the searched cell \citep{Stone1975}; our framework covers the common situation in which negative information is supplied by someone whose choice of what to report depends on the target locations, such as cleared-area reports, released exploration blocks or defect-free inspection logs. The same structure arises in scenario analysis, including its spatial form in which a panel of experts locates future events on a map \citep{CalleoPillaDiZio2025}: when experts who know which scenarios remain plausible rule out related scenarios or zones, the renormalised probabilities of the remaining ones are the naive posterior of this paper, and Proposition~\ref{prop:car} states when they are correct.

How can the protocol be known? Many disclosures follow written rules, such as relinquishment rules for exploration licences or clearance standards in search and rescue, and the protocol can then be read off the rule. Otherwise it can be elicited, at least qualitatively, from those who know how the discloser operates; our results show that the direction of the protocol matters more than its strength, and that the costliest error is to treat a soft preference as a deterministic rule (Table~\ref{tab:misspec} and Figure~\ref{fig:intensity}c). Within a parametric family the proximity can also be learned from the disclosure itself, and the averaged analysis recovered most of the benefit of knowing $\lambda$ in our simulations and in the application. The family remains an assumption: a discloser whose selection weight is not monotone (Proposition~\ref{prop:nonmono}) can bias the analysis in either direction, and when his motivation is unclear we recommend reporting the posteriors under the plausible protocols side by side with the naive one.

The signs of Theorem~\ref{thm:fkg} require only an attractive field, but the size of every effect depends on the neighbourhood structure and on a homogeneous interaction, which in the application summarises with one parameter all the clustering not explained by geology, and which differs between the two halves of the region. Because the selection term multiplies prior odds, it amplifies any misstatement of sector-level occupancy, as the $5$\,km analysis and the transfer of parameters between halves show; sector-level predictive checks are therefore part of the method. Richer priors, such as second-order neighbourhoods, a spatially varying interaction or latent Gaussian fields, fit into the same framework unchanged, because the selection weight depends on the field only through the occupancy of the admissible regions.

The Murchison application adds two practical lessons. First, when strong covariates are available they determine the first decisions, and the protocol matters for what comes next: for calibration and for the order in which the remaining sectors are searched. Second, the protocol correction is only as good as the prior model on which it operates. Our out-of-sample checks support the conclusions but cannot replace a validation on records of real disclosures, documenting both the rule followed by the discloser and the targets found afterwards; assembling such records is the most useful next step for applications.

Several extensions are natural. A continuous prior on the proximity, learned from repeated disclosures by the same party, would turn the averaging used here into a fully Bayesian treatment of the protocol, and exchange-type algorithms for doubly intractable posteriors \citep{Moller2006} would do the same for $\theta$. Sequential revelations interleaved with search lead to a dynamic programme, and a host whose objective conflicts with the searcher's turns the problem into one of Bayesian persuasion \citep{KamenicaGentzkow2011}. Continuous-space analogues based on log-Gaussian Cox processes or Gaussian Markov random field approximations \citep{RueHeld2005} would extend the framework to point-referenced targets, and on large domains the prior field could also be supplied by predictive models that embed geostatistical covariance structure, such as spatially informed transformers \citep{Calleo2026}. Finally, single-site Gibbs sampling mixes slowly near criticality, and cluster algorithms \citep{SwendsenWang1987} adapted to the selection weights would be a useful development.

\section*{Acknowledgements}
The authors used an AI assistant (Claude, Anthropic) to help draft and edit the text, implement and run the code and produce the figures, in line with Wiley's guidelines on the use of AI tools. All content was reviewed, verified and edited by the authors, who take full responsibility for it.

\section*{Conflict of interest}
The authors declare no conflict of interest.

\section*{Data availability statement}
The Murchison data are distributed with the R package \texttt{spatstat.data} \citep{BaddeleyRubakTurner2015}. All other results are generated by the code provided in the Supporting Information, which reproduces every number, table and figure from fixed random seeds.

\section*{Supporting information}
Additional information for this article is available online.\\
Appendix S1. Numerical checks of the exact computations and of the Gibbs samplers; Monte Carlo replay of the lattice game; other positions of the revealed vertex and a free boundary; a non-monotone host; disclosers of finite proximity and robustness of the simulation study; convergence diagnostics.\\
Appendix S2. Further details of the Murchison analysis: lattice construction, estimation and its Monte Carlo error, choice of resolution, propagation of parameter uncertainty, MCMC convergence diagnostics, resolution sensitivity, standard parametrisation, disclosers of finite proximity and out-of-sample checks.\\
Figure S1. Calibration of exact posteriors in simulated games.\\
Figure S2. One replication of the simulation study under the proximal discloser.\\
Figure S3. Selection term of a non-monotone host.\\
Figure S4. Stochastic-approximation trace for the Murchison maximum likelihood estimate.\\
Tables S1--S7. Checks of closed forms; disclosers of finite proximity; robustness of the simulation study; sector-level predictive check at two resolutions; sensitivity of the disclosure analysis; misspecified proximity in the Murchison analysis; out-of-sample checks.\\
Code S1. Python code reproducing all results.

\bibliographystyle{sjs}
\bibliography{references}

\vspace{1em}
\noindent Address for correspondence: Yuri Calleo, Department of Economics, Statistics and Business, Universitas Mercatorum, Piazza Mattei 10, 00186 Rome, Italy.\\
E-mail: \texttt{yuri.calleo@unimercatorum.it}

\appendix
\renewcommand{\thesection}{\Alph{section}}
\section{Proofs}\label{app:proofs}

Throughout, $\mu_R(\cdot)=p(\cdot\mid X_R=0)$ denotes the naive posterior and $\mathbb{E}_R$ its expectation. By~\eqref{eq:posterior}, the protocol-aware posterior is the $W_R$-tilt of $\mu_R$,
\begin{equation}\label{eq:tilt}
\pi(x\mid\mathcal{D})=\frac{\mu_R(x)\,W_R(x)}{\mathbb{E}_R\{W_R(X)\}},\qquad\text{so}\qquad \pi_s=\frac{\mathbb{E}_R\{W_R(X)X_s\}}{\mathbb{E}_R\{W_R(X)\}}.
\end{equation}

\begin{proof}[Proof of Theorem~\ref{thm:decomp}]
From~\eqref{eq:posterior},
\[
\frac{\pi_s}{1-\pi_s}=\frac{\sum_{x:\,x_s=1,\,x_R=0}p(x)W_R(x)}{\sum_{x:\,x_s=0,\,x_R=0}p(x)W_R(x)}
=\frac{P(X_s=1,X_R=0)\,\mathbb{E}\{W_R\mid X_s=1,X_R=0\}}{P(X_s=0,X_R=0)\,\mathbb{E}\{W_R\mid X_s=0,X_R=0\}}.
\]
Taking logarithms, the first factor gives $\operatorname{logit}P(X_s=1\mid X_R=0)=\operatorname{logit}P(X_s=1)+\Gamma_s(R)$ and the second gives $\Lambda_s(R)$. No property of $p$ other than $P(X_s=j,X_R=0)>0$ for $j=0,1$ is used.
\end{proof}

\begin{proof}[Proof of Proposition~\ref{prop:car}]
If $W_R$ is constant on $\{x_R=0\}$, it cancels in~\eqref{eq:tilt}. Conversely, if $W_R(x)\neq W_R(y)$ for some $x,y$ with $x_R=y_R=0$, then for any prior with full support the posterior odds of $x$ against $y$ equal $\{p(x)W_R(x)\}/\{p(y)W_R(y)\}\neq p(x)/p(y)$. For the ignorant host, conditionally on an empty revelation, $W_R(x)=g(R\mid c)$ does not depend on $x$. For a kernel host, let $R'\in\mathcal{R}_c$ with $v\in R'\setminus R$, let $x$ satisfy $x_R=x_{R'}=0$, and let $y$ equal $x$ except $y_v=1$. Then $Z_\lambda(y,c)\le Z_\lambda(x,c)-\kappa_\lambda(R',c)<Z_\lambda(x,c)$, so $W_R(y)>W_R(x)$.
\end{proof}

\begin{proof}[Proof of Proposition~\ref{prop:classical}]
If the prize is at $c$, all $\binom{n-1}{m}$ admissible $m$-subsets are empty; if it is at $t\neq c$, exactly $\binom{n-2}{m}$ are. Hence for an observed empty $R$, $\pi_c\propto n^{-1}\binom{n-1}{m}^{-1}$ and $\pi_t\propto n^{-1}\binom{n-2}{m}^{-1}$ for each of the $n-1-m$ vertices $t\notin R\cup\{c\}$. Since $\binom{n-2}{m}/\binom{n-1}{m}=(n-1-m)/(n-1)$,
\[
\pi_c=\frac{(n-1-m)/(n-1)}{(n-1-m)/(n-1)+(n-1-m)}=\frac1n,\qquad \pi_t=\frac{1-1/n}{n-1-m}=\frac{n-1}{n(n-1-m)}.\qedhere
\]
\end{proof}

\begin{proof}[Proof of Theorem~\ref{thm:indep}]
Here $W_R(x)=1/N_c(x)$, and $N_c$ depends on $x$ only through $x_{V\setminus\{c\}}$. Under independence $X_c$ is independent of $(X_{V\setminus\{c\}})$ under $\mu_R$, so~\eqref{eq:tilt} gives $\pi_c=\rho$. For $s\notin\{c\}\cup R$, let $K$ be the number of empty vertices in $V\setminus\{c,R,s\}$; then $K\sim\mathrm{Bin}(n-3,1-\rho)$ independently of $X_s$, and $N_c=1+K+(1-X_s)$. By~\eqref{eq:tilt},
\[
\frac{\pi_s}{1-\pi_s}=\frac{\rho\,e_1}{(1-\rho)\,e_2},\qquad e_1=\mathbb{E}\Big\{\frac{1}{1+K}\Big\},\quad e_2=\mathbb{E}\Big\{\frac{1}{2+K}\Big\}.
\]
Writing $q=1-\rho$ and using $\mathbb{E}(t^K)=(\rho+qt)^{n-3}$,
\begin{align*}
e_1&=\int_0^1(\rho+qt)^{n-3}\,\mathrm{d}t=\frac{1-\rho^{n-2}}{(n-2)q},\\
e_2&=\int_0^1t(\rho+qt)^{n-3}\,\mathrm{d}t=\frac{1}{q^2}\Big\{\frac{1-\rho^{n-1}}{n-1}-\frac{\rho(1-\rho^{n-2})}{n-2}\Big\}.
\end{align*}
Multiplying $\rho e_1$ and $qe_2$ by $(n-1)(n-2)q$ gives $(n-1)\rho(1-\rho^{n-2})$ and $(n-2)(1-\rho^{n-1})-(n-1)\rho(1-\rho^{n-2})$ respectively, whose sum is $(n-2)(1-\rho^{n-1})$; this yields~\eqref{eq:indep}. For (a) and (b), write $k=n-2$ and
\[
\frac{\pi_s}{\pi_c}=\frac{k+1}{k}\,h(\rho),\qquad h(\rho)=\frac{1-\rho^k}{1-\rho^{k+1}}=1-\Big(\sum_{j=0}^{k}\rho^{-j}\Big)^{-1}.
\]
Each $\rho^{-j}$ is decreasing in $\rho$, so $h$ is strictly decreasing on $(0,1)$, with $h(0^+)=1$ and $h(1^-)=k/(k+1)$. Hence $\pi_s/\pi_c$ decreases strictly from $(k+1)/k=(n-1)/(n-2)$ to $1$, and is strictly greater than $1$ on $(0,1)$. Part (c) is~\eqref{eq:indep} with $n=3$.
\end{proof}

\begin{proof}[Proof of Lemma~\ref{lem:monotone}]
For a kernel host, $Z_\lambda(x,c)$ is a positive combination of the non-increasing functions $\mathbf{1}(x_{R'}=0)$, hence non-increasing, and on $\{x_R=0\}$ it is bounded below by $\kappa_\lambda(R,c)>0$; thus $W_R=\kappa_\lambda(R,c)/Z_\lambda$ is non-decreasing. The uniform host is the case $\lambda=0$. For the proximal host, let $x\le y$ coordinatewise with $x_R=y_R=0$. The set of empty admissible regions under $y$ is contained in that under $x$ and contains $R$, so $\delta(x)\le\delta(y)\le d(c,R)$. If $\delta(x)<d(c,R)$ then $W_R(x)=0\le W_R(y)$. If $\delta(x)=d(c,R)$ then $\delta(y)=d(c,R)$ and $E_{\delta}(y)\le E_{\delta}(x)$, so $W_R(x)=1/E_\delta(x)\le1/E_\delta(y)=W_R(y)$. The distal case is symmetric.
\end{proof}

\begin{proof}[Proof of Theorem~\ref{thm:fkg}]
Write an attractive pairwise binary field as $p(x)\propto\exp\{\sum_va_vx_v+\sum_{\{u,v\}\in E}J_{uv}x_ux_v\}$ with $J_{uv}\ge0$; for~\eqref{eq:autologistic}, $a_v=\alpha-\beta\deg(v)$ and $J_{uv}=2\beta$. Because $(x\vee y)_u(x\vee y)_v+(x\wedge y)_u(x\wedge y)_v\ge x_ux_v+y_uy_v$, $p$ satisfies the FKG lattice condition $p(x\vee y)p(x\wedge y)\ge p(x)p(y)$, and therefore the FKG inequality $\mathbb{E}(fg)\ge\mathbb{E}(f)\mathbb{E}(g)$ holds for all non-decreasing $f,g$ \citep{FKG1971, Holley1974}.

(i) Take $f(x)=x_s$ (non-decreasing) and $g(x)=-\mathbf{1}(x_R=0)$ (non-decreasing). Then $P(X_s=1,X_R=0)\le P(X_s=1)P(X_R=0)$, i.e.\ $P(X_s=1\mid X_R=0)\le P(X_s=1)$, so $\Gamma_s\le0$.

(ii) Fixing $x_R=0$ in an attractive pairwise field leaves an attractive pairwise field on $\{0,1\}^{V\setminus R}$ (only the main effects change), so $\mu_R$ satisfies the FKG inequality. With $f=W_R$ (non-decreasing by monotonicity) and $g(x)=x_s$,~\eqref{eq:tilt} gives $\pi_s=\mathbb{E}_R(W_RX_s)/\mathbb{E}_R(W_R)\ge\mathbb{E}_R(X_s)=P(X_s=1\mid X_R=0)$. By Theorem~\ref{thm:decomp}, $\Lambda_s=\operatorname{logit}\pi_s-\operatorname{logit}P(X_s=1\mid X_R=0)\ge0$. This argument applies to $s=c$ as well. Part (iii) is a restatement of (ii).
\end{proof}

\begin{proof}[Proof of Corollary~\ref{cor:ranking}]
By Theorem~\ref{thm:decomp} and~\eqref{eq:gamma}, $\operatorname{logit}\pi_s=\operatorname{logit}\tilde\pi_s+\Lambda_s(R)$ for every $s\notin R$. Hence $\pi_{s_1}>\pi_{s_2}$ if and only if $\operatorname{logit}\tilde\pi_{s_1}+\Lambda_{s_1}(R)>\operatorname{logit}\tilde\pi_{s_2}+\Lambda_{s_2}(R)$. If $\Lambda_s(R)$ is constant in $s$, the two orderings coincide.
\end{proof}

\begin{proof}[Proof of Proposition~\ref{prop:nonmono}]
As in the proof of Theorem~\ref{thm:fkg}(ii), $\mu_R$ satisfies the FKG inequality. With $f=-W_R$ and $g(x)=x_s$, both non-decreasing, $\mathbb{E}_R(W_RX_s)\le\mathbb{E}_R(W_R)\mathbb{E}_R(X_s)$, so that~\eqref{eq:tilt} gives $\pi_s\le P(X_s=1\mid X_R=0)$, and Theorem~\ref{thm:decomp} gives $\Lambda_s(R)\le0$.
\end{proof}

\begin{proof}[Proof of Corollary~\ref{cor:indep}]
Under independence $\Gamma_s=0$ for $s\notin R$, so Theorem~\ref{thm:fkg}(iii) gives $\pi_s\ge\rho$. Because $W_R$ does not depend on $x_c$ and the coordinates are independent, $X_c$ is independent of $(W_R(X),X_R)$ under $p$, hence under $\mu_R$, and~\eqref{eq:tilt} gives $\pi_c=\rho$. For the kernel, proximal and distal hosts (and the uniform host, $\lambda=0$), $W_R$ depends on $x$ only through the indicators $\mathbf{1}(x_{R'}=0)$, $R'\in\mathcal{R}_c$, and every admissible region excludes $c$.
\end{proof}

\begin{proof}[Proof of Theorem~\ref{thm:reversal}]
We first bound $\pi_s$ from above. On $\{x_R=0\}$ we have $\kappa_\lambda(R,c)\le Z_\lambda(x,c)\le\sum_{R'}\kappa_\lambda(R',c)$, so $W_R\in[B_\lambda^{-1},1]$ and, by~\eqref{eq:tilt}, $\pi_s\le B_\lambda\,P(X_s=1\mid X_R=0)$. For $x$ with $x_R=0$ and $x_s=1$, let $x'$ be obtained by setting $x_K=0$. Because $K$ is a connected component containing a $0$ (on $R$) and a $1$ (at $s$), at least one edge of $K$ is in disagreement under $x$, whereas all edges of $K$ agree under $x'$ and no edge leaves $K$. Hence $\log p(x')-\log p(x)\ge\beta-|\alpha||K|$. The map $x\mapsto x'$ is at most $2^{|K|}$-to-one and lands in $\{x_K=0\}\subseteq\{x_R=0\}$, so
\[
P(X_s=1,X_R=0)\le2^{|K|}e^{|\alpha||K|-\beta}P(X_K=0)\le2^{|K|}e^{|\alpha||K|-\beta}P(X_R=0),
\]
which gives the first part of~\eqref{eq:reversal}.

We now bound $\pi_c$ from below. By Lemma~\ref{lem:monotone} and Theorem~\ref{thm:fkg}(iii), $\pi_c\ge P(X_c=1\mid X_R=0)$, and since $p$ factorises over connected components, $P(X_c=1\mid X_R=0)=P(X_c=1)\ge P(X_{K'}\equiv1)$. Let $A(x)$ be the number of agreeing edges of $K'$. The two constant configurations on $K'$ have weights $e^{\beta|E_{K'}|}$ and $e^{\alpha|K'|+\beta|E_{K'}|}$; every other configuration has $A\le|E_{K'}|-1$ and weight at most $e^{|\alpha||K'|+\beta(|E_{K'}|-1)}$. Therefore
\[
P(X_{K'}\equiv1)\ge\frac{e^{\alpha|K'|}}{1+e^{\alpha|K'|}+2^{|K'|}e^{|\alpha||K'|}e^{-\beta}}\;\longrightarrow\;\frac{e^{\alpha|K'|}}{1+e^{\alpha|K'|}}.
\]
For part~(b), let $G$ be connected and let $x$ satisfy $x_R=0$ and $x\neq0$. Because $G$ is connected and $R$ is non-empty, some edge joins a vertex in state one to a vertex in state zero, so $\log p(x)-\log p(\mathbf{0})\le|\alpha|n-\beta$. There are fewer than $2^n$ such configurations, hence $P(X_v=1\mid X_R=0)\le P(X\neq0\mid X_R=0)\le2^ne^{|\alpha|n-\beta}$, and the bound $\pi_v\le B_\lambda P(X_v=1\mid X_R=0)$ obtained above completes the proof.\qedhere
\end{proof}

\begin{proof}[Proof of Theorem~\ref{thm:omission}]
Under the proximal host $q_{\mathrm P}(R\mid x,c)>0$ implies $d(c,R)=\delta(x)$, i.e.\ no admissible region strictly closer to $c$ than $R$ is empty under $x$. The posterior~\eqref{eq:posterior} is supported on $\{x:q_{\mathrm P}(R\mid x,c)>0\}$, which proves~\eqref{eq:omission}; for single-vertex regions $d(c,\{v\})=d(c,v)$. The distal case is identical. For the limit, fix $x$ with $x_R=0$ and write
\[
q_\lambda(R\mid x,c)=\Big\{\sum_{R'\in\mathcal{R}_c:\,x_{R'}=0}e^{-\lambda\{d(c,R')-d(c,R)\}}\Big\}^{-1}.
\]
As $\lambda\to+\infty$, a term with $d(c,R')<d(c,R)$ diverges, terms with $d(c,R')>d(c,R)$ vanish and terms with $d(c,R')=d(c,R)$ equal one; hence $q_\lambda(R\mid x,c)\to q_{\mathrm P}(R\mid x,c)$ for every $x$. Numerator and denominator of~\eqref{eq:posterior} are finite sums and converge, and the limiting denominator is the positive probability of $\mathcal{D}$ under the proximal host.
\end{proof}

\end{document}